\documentclass[aps,floatfix,amsmath,nofootinbib,amssymb,superscriptaddress]{revtex4}
\usepackage{overpic}
\usepackage{amssymb}
\usepackage{indentfirst}
\usepackage{feynmf}
\usepackage{slashed}
\usepackage{cases}
\usepackage{color}
\usepackage{multirow}
\usepackage{epstopdf}
\usepackage{graphicx,color,bm}
\usepackage{epstopdf}
\usepackage{float}

\usepackage[colorlinks,
            citecolor=blue,
            anchorcolor=red,
            menucolor=red,
            linkcolor=red,
            filecolor=red,
            runcolor=red,
            urlcolor=blue,
            frenchlinks=red]{hyperref}

\begin{document}

\title {Twist-3 effects of the beam single spin asymmetry $A_{LU}^{\sin \phi_h}$ in SIDIS process}

\author{Shi-Chen Xue}
\affiliation{School of Physics and Advanced Energy,
Henan University of Technology, Zhengzhou, Henan 450001, China}
\affiliation{School of Physics, Zhengzhou University, Zhengzhou, Henan 450001, China}
\author{Yumeng Qiao}
\affiliation{School of Physics and Advanced Energy,
Henan University of Technology, Zhengzhou, Henan 450001, China}
\author{Keyang She}
\affiliation{Institute of Frontier and Interdisciplinary Science, Shandong University, Qingdao, Shandong 266237, China}
\author{Wenjuan Mao}
\email{wenjuanmao@zknu.edu.cn}
\affiliation{School of Physics and Telecommunication Engineering, Zhoukou Normal University, Zhoukou 466000, China}
\author{Yongliang Yang}
\email{yangyl@qdu.edu.cn}
\affiliation{Centre for Theoretical and Computational Physics, College of Physics, Qingdao University, Qingdao, Shandong, 266071, China}
\author{Xiaoyu Wang}
\email{xiaoyuwang@zzu.edu.cn (Corresponding Author)}
\affiliation{School of Physics, Zhengzhou University, Zhengzhou, Henan 450001, China}

\begin{abstract}

We investigate the beam single-spin asymmetry~(BSA) with a \(\sin\phi_h\) modulation in the semi-inclusive deep-inelastic scattering~(SIDIS) process involving a positive pion produced in the final state, where the unpolarized proton target is scattered by a longitudinally polarized electron beam. 
The asymmetry originates from genuine twist-3 contributions, which involve both the convolutions of twist-3 parton distribution functions (PDFs) and twist-2 fragmentation functions (FFs), namely, \(e H_1^\perp\) and \(g^\perp D_1\), as well as those of twist-2 PDFs and twist-3 FFs, namely, \(f_1\widetilde{G}^\perp\) and \(h_1^\perp\widetilde{E}\). 
The twist-3 PDFs and FFs are evaluated within the same spectator-model framework, while the twist-2 inputs are taken from existing parameterizations.
We present numerical estimates of the asymmetry and compare our results with the CLAS measurements. 
We find that our calculations reasonably reproduce the overall trend of the experimental data. In particular, the contributions from twist-3 FFs associated with quark-gluon-quark ($qgq$) correlations play important roles in the BSA and cannot be neglected. This finding provides a nontrivial indication of the limitations of the Wandzura-Wilczek approximation. Further experimental constraints and more precise extractions of twist-3 PDFs and FFs are essential for elucidating the nonperturbative nature of twist-3 correlation functions and advancing our understanding of the three-dimensional spin structure of the nucleon and the hadronization mechanism.

\end{abstract}

\pacs{}
\keywords{}
\maketitle

\section{INTRODUCTION}
The study of hadron structure is an active subject in QCD spin physics and hadron physics. 
Understanding the parton structure of the hadron depends on our knowledge of parton
distribution functions (PDFs) and fragmentation functions (FFs).
As physical observables, the single spin asymmetries (SSAs) appearing in the semi-inclusive deep inelastic scattering (SIDIS) have been useful tools to access information from PDFs and FFs~\cite{bdr,D'Alesio:2007jt,Barone:2010ef,Boer:2011fh}.
Substantial SSAs in the SIDIS process were measured by the HERMES Collaboration~\cite{hermes00,hermes01,hermes03,hermes05,hermes07,hermes09,hermes10}, the COMPASS Collaboration~\cite{compass05,compass06,compass10,Adolph:2012sn,Adolph:2012sp}, and the Jefferson Lab (JLab)~ \cite{clas04,clas10,Qian:2011py,Aghasyan:2011ha,Aghasyan:2011zz}.
In the meantime, initiated by the complete calculation of SSAs in the one-photon exchange approximation in the SIDIS process with both beam and target polarization~\cite{Bacchetta:2006tn}, developments arise with the investigation of model and parameterization results of PDFs and FFs.

As a particular case, beam single-spin asymmetry~(BSA) with $\sin\phi_h$ modulation
emerges in the SIDIS process with longitudinally polarized lepton beams and unpolarized targets.
Notably, BSA $A_{LU}^{\sin \phi_h}$ are objects from the contribution of the genuine twist-3 effects~\cite{Bacchetta:2006tn}.
Twist-3 functions encode quark-gluon-quark correlations inside the nucleon~\cite{Avakian:2019drf,Anselmino:2020vlp} and offer rare insights into the origin of hadron mass~\cite{Accardi:2020iqn}, which go beyond the probabilistic parton picture of twist-2.
The study of twist-3 effects is crucial to explain the spin asymmetries in SIDIS, as they not only provide indispensable corrections for extracting leading-twist quantities but also offer valuable insight into the three-dimensional structure of hadrons as well as
the hadronization mechanism. Thus, the study of the BSA constitutes a frontier for both theoretical developments and experimental measurements.

Due to the genuine twist-3 property of BSA, the cross section of the process is suppressed by ${\cal O}(M/Q)$. This leads to a rather small physical observable, which makes the measurement difficult compared to the twist-2 observable. However, the BSA becomes accessible with a fixed proton target rather than colliding beams~\cite{CLAS:2021opg}.
Several experimental measurements of BSA in SIDIS process were performed~\cite{Aira00, HERMES:2001hbj, Aira07, Adol14, Gohn14, Aira19, CLAS:2021opg, CLAS:2025asy}.
Recently, CLAS Collaboration has reported the multidimensional high precision measurements of BSA in electroproduction of $\pi^{+}$ and charged-kaon at valence region in Ref.~\cite{CLAS:2021opg,CLAS:2025asy}. 
In principle,
these multidimensional high precision data should offer detailed information, providing new opportunities to constrain twist-3 effects in SIDIS and to test the Wandzura-Wilczek (WW) approximation~\cite{Wandzura:1977qf}.
Under the pure WW approximation, all genuine twist-3 quark-gluon-quark correlations are neglected; interpretations of the measurement predict zero asymmetry~\cite{Bastami:2018xqd}, which directly contradicts the experimental data.

Applying the WW approximation to FFs, theoretical interpretations are governed by contributions from two different mechanisms~\cite{Mao:2013waa}: the convolution of the twist-3 PDF $e$ and the Collins FF $H^\perp_1$, and the convolution of the T-odd chiral-even twist-3 PDF $g^\perp$ and the unpolarized FF $D_1$. 
By using two different
choices for the propagator of the axial-vector diquark,
together with different relations between the quark flavors and the diquark types, two sets of the
twist-3 PDFs $e$ and $g^\perp$ in the spectator model are present in Ref.~\cite{Mao:2013waa}.
Set 1 adopts a complicated propagator for the axial-vector diquark ($uu$ and $ud$) with a fitted axial-vector/scalar ratio given by Ref.~\cite{Bacchetta:2008af}. In contrast, Set 2 employs a simple propagator for axial-vector diquarks with the axial-vector/scalar ratio fixed by SU(4) spin-flavor symmetry and assumes that the axial-vector diquarks are mass-degenerate, which has been shown to best reproduce the recent CLAS data~\cite{CLAS:2021opg}.

The first extraction of the $e$ was performed from dihadron production in SIDIS using CLAS data, showing that the proton flavor combination of the $e$ is non-zero~\cite{Courtoy:2022kca}.
Recently, the impact of the DGLAP evolution effect of $e$ on the BSA was systematically studied in the dihadron production through the SIDIS process, containing the $e H_1^\sphericalangle$ and $f_1 \widetilde{G}^\sphericalangle$, and the negligible contribution from $f_1\otimes\widetilde{G}^\sphericalangle$ supports the Wandzura-Wilczek approximation on twist-3 FFs~\cite{Li:2025iuo}.
Within presently available models, one may observe that the contribution from the $eH^\perp_1$ term dominates across most kinematical regions, indicating that $e$ plays an essential role in the study of BSA~\cite{Mao:2013waa,Schweitzer:2003uy,Li:2025iuo}.

Twist-3 fragmentation functions are often omitted in simplified treatments in previous theoretical work.
However, twist‑3 FFs carry rich non-perturbative information on hadronization, describing multiparton interactions, spin effects, and transverse momentum dynamics during quark fragmentation. To achieve a complete theoretical description for $A_{LU}^{\sin\phi_h}$, taking all twist-3 effects into account, the terms $f_1\tilde{G}^\perp$ and $h_1^\perp\tilde{E}$ related to twist‑3 FFs should not be neglected~\cite{Bacchetta:2006tn}. 
In this work, we incorporate all twist-3 effects, not only the contributions from $e H^\perp_1$, $g^\perp D_1$, but also the twist-3 effects $qgq$ FF correlator from $f_1 \tilde{G}^{\perp }$ and $h_1^{\perp } \tilde{E}$. We numerically calculate the ratio $F_{LU}^{\sin\phi_h}/ F_{UU}$ of positive pion production in the SIDIS process at the kinematical region of CLAS and compare it with the corresponding experimental data.
We employ available parameterized results for the twist-2 functions, while evaluating the twist-3 functions using the
spectator model.

The paper is organized as follows. In Sec.~\ref{formalisms}, we present the theoretical framework for the $\sin \phi_h$ azimuthal asymmetry in SIDIS process with a longitudinally polarized lepton beam scattering off an unpolarized proton target. In Sec.~\ref{numerical}, we present numerical estimates of the ratio $F_{LU}^{\sin \phi_h}/F_{UU}$ in positive pion produced SIDIS process at the kinematics of CLAS and compare our results with the measurement. We summarize our work in Sec.~\ref{conclusion}.

\section{FORMALISM OF THE ASYMMETRY $A_{LU}^{\sin \phi_h}$ IN SIDIS PROCESS}
\label{formalisms}

\begin{figure}
  \centering
  \includegraphics[width=0.5\columnwidth]{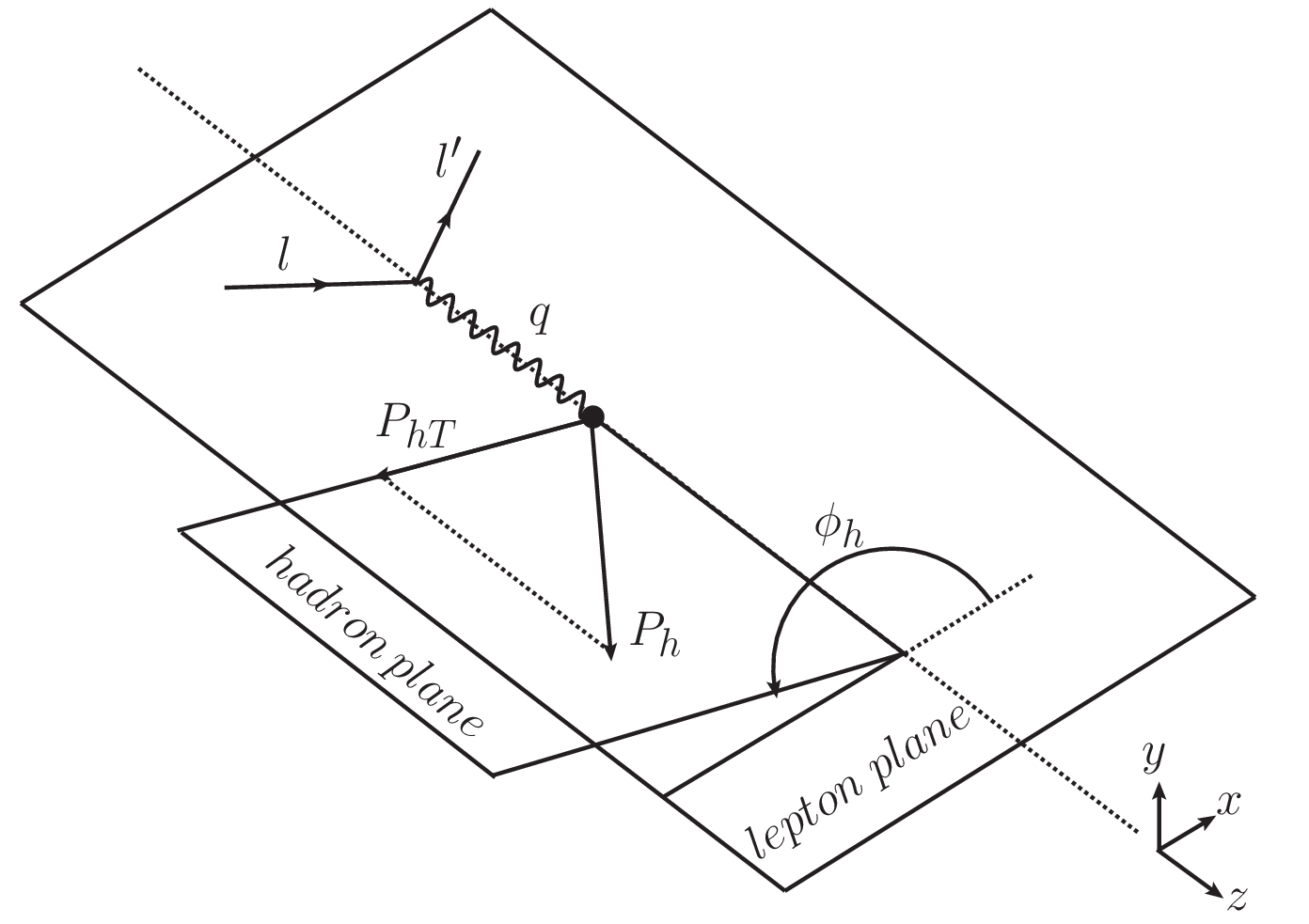}
  \caption{Reference frame of the SIDIS process.  }
  \label{fig:SIDIS}
\end{figure}

In this section, we present the formalism of $A_{LU}^{\sin \phi_h}$ asymmetry for positive pion produced in SIDIS process with longitudinally polarized electron
beam scattering unpolarized proton target,
\begin{equation}
\label{eq:sidis}
e(\ell)+p(P) \longrightarrow e(\ell^\prime)+h(P_h)+X(P_X),
\end{equation}
where $\ell$ and $\ell'$ denote the four-momenta of the incoming and scattered electrons, respectively; $P$ and $P_h$ represent the four-momenta of the proton target $p$ and the final state hadron $h$ (which is $\pi^+$ in this work), respectively.
The reference frame of the process is depicted in Fig.~\ref{fig:SIDIS}, in which the momentum direction of the virtual photon defines the $z$ axis in accordance with the Trento conventions~\cite{Bacchetta:2004jz}.
$q=\ell-\ell^\prime$ denotes the four-momentum of the virtual photon with invariant mass squared $Q^2=-q^2$.
$\bm{P}_{hT}$ is the component of $P_h$ that is transverse to the virtual photon momentum direction~($z$ axis).
$\phi_h$ represents the azimuthal angle between the lepton plane and the hadron plane.
Furthermore, we introduce the following variables to express the physical observables: 
\begin{align}
&x = \frac{Q^2}{2\,P\cdot q},~~~
y = \frac{P \cdot q}{P \cdot l},~~~
z = \frac{P \cdot P_h}{P\cdot q},~~~\nonumber\\
&\gamma={2Mx\over Q},~~~
s=(P+\ell)^2,~~~
W^2=(P+q)^2,~~~
\end{align}
where $x$ is the Bjorken variable; $y$ is the inelasticity; $z$ is the longitudinal momentum fraction of the final-state hadron;  $s$ denotes the center of mass energy squared of the $e$-$p$ system; $W$ represents the invariant mass of the unobserved final state hadronic system and is related to $Q^2$ by $W^2=\frac{1-x}{x}Q^2$.
The variables $x$ and $y$ are related to $Q^2$ through $xy=\frac{Q^2}{s}$ (actually, $xy=\frac{Q^2}{s-m_\ell^2-M^2}$), while the lepton mass $m_\ell$ and proton mass $M$ are neglected in general.

Assuming single-photon exchange, the differential cross section of SIDIS for a longitudinally polarized electron beam with helicity $\lambda_e$ scattered off an unpolarized proton target is generally expressed as~\cite{Bacchetta:2006tn}
\begin{eqnarray}
\frac{d\sigma}{dx\, dy\, dz\, d\phi_h\, d^2\bm{P}_{hT}} =
\frac{\alpha^2}{xyQ^2}\,\frac{y^2}{2(1-\epsilon)}\left( 1+\frac{\gamma^2}{2x}\right)\,
\biggl[F_{UU}
+\lambda_e \sqrt{2\varepsilon(1-\varepsilon)} \sin\phi_h \,F^{\sin\phi_h}_{LU}\biggr], \label{eq:cs}
\end{eqnarray}
where $\alpha=e^2/(4\pi)$ is the fine structure constant, and $\epsilon$ is the ratio of the longitudinal and transverse photon flux:
\begin{eqnarray}
\epsilon=\frac{1-y-\frac{1}{4}\gamma^2y^2}{1-y+\frac{1}{2}y^2+\frac{1}{4}\gamma^2y^2}.
\end{eqnarray}
$F_{UU}$ stands for the unpolarized~(spin-averaged) structure function and $F^{\sin\phi_h}_{LU}$ represents the spin-dependent structure function, with the subscripts $U$~(unpolarized) or $L$~(longitudinally polarized) denoting the polarization states of the beam (first subscript) and the target (second subscript).

The two structure functions can be expressed as the convolutions of twist-2 and twist-3 PDFs and FFs~\cite{Bacchetta:2006tn}:
\begin{align}
& F_{UU} = {\cal C} \biggl[ f_1 D_1 \biggr],  \\
& F^{\sin\phi_h}_{LU} =\frac{2M}{Q}\,{\cal C}\biggl[
 \frac{\hat{\bm{h}}\cdot \bm{k}_T}{zM_h}
   \biggl(  x\,e \, H_1^{\perp }
   +\frac{M_h}{M}\,f_1\frac{\tilde{G}^{\perp }}{z}\biggr)
   + \frac{\hat{\bm{h}}\cdot \bm{p}_T}{M}
   \biggl(   x\, g^{\perp }  D_1
   + \frac{M_h}{M}\, h_1^{\perp } \frac{\tilde{E}}{z} \biggr)\biggr],  \label{eq:conv_ut}
\end{align}
where the notation $\mathcal{C}$ stands for the convolution of the transverse momentum
\begin{equation}
\label{eq:note_C}
\mathcal {C}\bigl[ \omega f  D \bigr]
= x\sum_q e_q^2 \int d^2 \bm{p}_T  d^2 \bm{k}_T \delta^{(2)}\bigl(z\bm{p}_T - \bm{P}_{hT}+\bm{k}_T  \bigr)\omega(\bm{p}_T,\bm{k}_T)
f^q(x,\bm{p}_T^2)\,D^q(z,\bm{k}_T^2).
\end{equation}
The unit vector can be introduced as 
 $\hat{\bm{h}} = \bm{P}_{hT} / |\bm{P}_{hT}|$ and $M_h$ is the mass of the final state hadron.
$\bm{p}_{T}$ denotes the intrinsic transverse momentum of the quark inside the target proton, and $\bm{k}_{T}$ is the transverse momentum of the final state hadron relative to the fragmentation quark. 

After integrating $\bm{k}_{T}$ for the $\delta$-function, one can obtain the expression of $F_{UU}$ as
\begin{equation}
F_{UU}
= x\sum_q e_q^2 \int d^2 \bm{p}_T
f_1(x,\bm{p}_T^2)\,D_1(z,(\bm{P}_{hT}-z\bm{p}_T)^2).
\label{eq:FUU1}
\end{equation}
Since the transverse momentum dependence of the PDF and FF is encoded by the Collins-Soper equation, which is complicated and cannot be analytically solved without the parameterization of the nonperturbative evolution kernel~\cite{Collins:2011zzd},
we assume a Gaussian form of transverse momentum dependence for $f_1(x,\bm{p}_{T}^2)$ and $D_1(z,\bm{k}_{T}^2)$ for simplicity~\cite{Anselmino:2008jk, Anselmino:2007fs, Anselmino:2013vqa, Lefky:2014eia}:
\begin{align}
f_1(x,\bm{p}_{T}^2) = f_1(x)\,\frac{1}{\pi  \langle p_T^2\rangle }\,\exp\left(-\frac{\bm{p}_{T}^2}{ \langle p_T^2\rangle }\right),\nonumber\\
D_1(z,\bm{k}_{T}^2) = D_1(z)\,\frac{1}{\pi  \langle k_T^2\rangle }\,\exp\left(-\frac{\bm{k}_{T}^2}{ \langle k_T^2\rangle }\right).
\label{eq:f1}
\end{align}
$\langle p_T^2\rangle$ and $\langle k_T^2\rangle$ represent the relevant averaged intrinsic transverse momenta squared for PDF and FF.
$f_1(x)$ and $D_1(z)$ represent the collinear PDF and FF, respectively. 
The Gaussian form of PDF and FF is suitable for describing nonperturbative effects at the CLAS energy scale~\cite{Anselmino:2013lza}.
Using Eqs.~(\ref{eq:FUU1}) and (\ref{eq:f1}), $F_{UU}$ can be rewritten as
\begin{equation}
F_{UU}(x,y,z,P_{hT})
= x\sum_q e_q^2 
f_1(x)\,D_1(z)\,
\frac{1}{\pi  (\langle k_{T}^2\rangle+z^2\langle p_T^2\rangle )}\,
\exp\left(-\frac{\bm{P}_{hT}^2}{ \langle k_T^2\rangle+z^2\langle p_T^2\rangle }\right).
\label{eq:FUU}
\end{equation}
Similarly, the spin-dependent structure function can
be written as 
\begin{align}
F^{\sin\phi_h}_{LU} (x,y,z,P_{hT})&=\frac{2Mx}{Q}\,\sum_q e_q^2 \int d^2 \bm{p}_T \nonumber\\
&\times
\biggl[
\frac{\hat{\bm{h}}\cdot (\bm{P}_{hT}-z\bm{p}_T)}{zM_h}
   \biggl(  x\,e(x,\bm{p}_T^2) \, H_1^{\perp }(z,(\bm{P}_{hT}-z\bm{p}_T)^2)
   +\frac{M_h}{M}\,f_1(x,\bm{p}_T^2)\frac{\tilde{G}^{\perp }(z,(\bm{P}_{hT}-z\bm{p}_T)^2)}{z}\biggr)\nonumber\\
   &+ \frac{\hat{\bm{h}}\cdot \bm{p}_T}{M}
   \biggl(   x\, g^{\perp }(x,\bm{p}_T^2)  D_1(z,(\bm{P}_{hT}-z\bm{p}_T)^2)
   + \frac{M_h}{M}\, h_1^{\perp }(x,\bm{p}_T^2) \frac{\tilde{E}(z,(\bm{P}_{hT}-z\bm{p}_T)^2)}{z} \biggr)\biggr] \;.  \label{eq:FUT}
\end{align}
The BSA can be expressed as the ratio of the spin-dependent and spin-averaged cross sections as 
\begin{eqnarray}
A^{\sin\phi_h}_{LU} =\frac{\mathcal {C}_\mathcal {F}\, \sqrt{2\varepsilon(1-\varepsilon)}F^{\sin\phi_h}_{LU}}{\mathcal {C}_\mathcal {F}\, F_{UU}},
\label{eq:ATU}
\end{eqnarray}
with
\begin{eqnarray}
\mathcal {C}_\mathcal {F}=\frac{\alpha^2}{xyQ^2}\,\frac{y^2}{2(1-\epsilon)}\left( 1+\frac{\gamma^2}{2x}\right).
\end{eqnarray}

\section{NUMERICAL CALCULATION}
\label{numerical}

In this section, we present the numerical estimate of the BSA $A^{\sin\phi_h}_{LU}$, considering all of the
contributions from $e H^\perp_1$, $g^\perp D_1$, $f_1 \tilde{G}^{\perp }$, and $h_1^{\perp } \tilde{E}$.
In the numerical calculation, we employ the parametrization of the twist-2 unpolarized PDF $f_1$, the twist-2 unpolarized FF $D_1$, the Collins function $H_1^\perp$, and the Boer-Mulders function $h^\perp_{1}$. As for the twist-3 PDFs $e$ and $g^\perp$, as well as the twist-3 FFs $\tilde{G}^{\perp}$ and $E$, we apply the spectator model results to perform the numerical estimate.

\subsection{Parametrization input of the twist-2 functions}
In order to obtain the numerical result, we need to utilize the 
collinear unpolarized distribution function $f_{1}(x)$, the collinear unpolarized fragmentation function $D_1(z)$, the Collins function $H_1^{\perp}(z,\bm k_T^2)$, and the Boer-Mulders function $h_1^{\perp }(x,\bm p_T^2)$ as the twist-2 inputs.
The unpolarized PDF $f_{1}(x)$ and FF $D_1(z)$ are adopted from the CT10 parametrization~\cite{Lai:2010vv} and the DSS parametrization~\cite{deFlorian:2007aj}, respectively.
For the transverse momentum widths of PDFs and FFs, we apply
$\langle p_T^2\rangle=0.25$ GeV$^2$ and $\langle k_T^2\rangle=0.2$ GeV$^2$ as given in Ref.~\cite{Anselmino:2006rv}.
$f_{1}(x)$ and $D_1(z)$ will follow the usual DGLAP evolution from the parametrization for the $Q^2$ dependence.

As for Collins function $H_1^{\perp}(z,\bm k_T^2)$, we use the parameterized
results~\cite{Anselmino:2015sxa} extracted from the $e^+ e^-$ annihilation data combined with the SIDIS data.
The Collins function has been adopted in the following parameterized form
\begin{align}
&H_1^{\perp}(z,\bm k_T^2)=\frac{z\,M_h}{2\,\bm{k}_{T}}\, \Delta^ND_{h/q^\uparrow}(z,\bm k_T^2),\nonumber    \\
&\Delta^ND_{h/q^\uparrow}(z,\bm k_T^2)=2\,\mathcal{N}^C_q(z)\,D_1(z)\,h(\bm k_T)\,\frac{1}{\pi  \langle k_T^2\rangle }\,\exp\left(-\frac{\bm{k}_{T}^2}{ \langle k_T^2\rangle }\right),
\end{align}
with $\mathcal{N}^C_q(z)$ parameterized as
\begin{align}
\mathcal{N}^C_q(z) = \mathcal{N}^C_q\,z^\gamma\, (1-z)^\delta\,\frac{(\gamma+\delta)^{(\gamma+\delta)}}{\gamma^\gamma \, \delta^\delta},
\end{align}
where $\mathcal{N}^C$ will be distinguished between the favored and disfavored functions. The function $h(\bm k_T)$, allowing for a possible modification of the $\bm{k}_{T}$ Gaussian width
of the Collins function with respect to the unpolarized FF, is defined as
\begin{align}
h(\bm k_T)=\sqrt{2e}\, \frac{\bm k_T}{M_C} \, \exp\left(-\frac{\bm{k}_{T}^2}{ M_C^2 }\right).
\end{align}
The values of the parameters obtained are taken from Ref.~\cite{Anselmino:2015sxa}.

The Boer–Mulders function has been
extracted from  $\cos \phi$ and $\cos 2\phi$ asymmetries in the unpolarized SIDIS process~\cite{Barone:2015ksa}, which turns out to be in agreement
with the multi-dimensional data released by the COMPASS and HERMES Collaborations. For consistency, we adopt the parameterized
results from Ref.~\cite{Barone:2015ksa} for the Boer–Mulders function $h_1^{\perp }(x,\bm p_T^2)$:
\begin{align}
&h_1^{\perp}(x,\bm p_T^2)=-\frac{M}{\bm{p}_{T}}\, \Delta f_{q^{\uparrow}/p}(x,\bm p_T^2),\nonumber    \\
&\Delta f_{q^{\uparrow}/p}(x,\bm p_T^2)=\Delta f_{q^{\uparrow}/p}(x)\,\sqrt{2e}\,\frac{\bm p_T}{M_{BM}}\,\exp\left(-\frac{\bm p_T^2}{M_{BM}^2}\right)\,\frac{1}{\pi  \langle p_T^2\rangle }\,\exp\left(-\frac{\bm{p}_{T}^2}{ \langle p_T^2\rangle }\right),
\end{align}
with 
\begin{align}
\Delta f_{q^{\uparrow}/p}(x) = N_q\,\frac{(\alpha_q+\beta_q)^{(\alpha_q+\beta_q)}}{\alpha_q^{\alpha_q} \, \beta_q^{\beta_q}}\,x^{\alpha_q}\, (1-x)^{\beta_q}\,f_1(x),
\end{align}
where $f_1(x)$ is the collinear unpolarized PDF.
The limited coverage in $x$ for the $\cos \phi$ and $\cos 2\phi$ measurements from COMPASS and HERMES prevents a clean extraction of the full $x$-dependence of the Boer-Mulders function. It is worth noting that a simplified ansatz was adopted in Ref.~\cite{Barone:2015ksa}, where $\Delta f_{q\uparrow/p}(x)$ is taken to be proportional to $f_1(x)$ by putting $\alpha_q=\beta_q=0$.
Thus, the values of the parameters obtained are also taken from Ref.~\cite{Barone:2015ksa} for agreement.

\subsection{Model calculation of the twist-3 PDFs $e$ and $g^\perp $}
In this subsection, we present the twist‑3 PDFs $e(x, \bm p_T^2)$ and $g^\perp(x,\bm p_T^2)$ for the valence quarks inside the proton in a spectator model, incorporating contributions from both scalar and axial‑vector diquarks following our previous calculation in Ref.~\cite{Mao:2013waa}. 

The arbitrary PDFs $f$ of $u$ and $d$ valence quarks can generally be expressed as~\cite{Bacchetta:2008prd,Bacchetta:plb578,Jakob:1997npa}
\begin{align}
&f^u=c_s^2 f^s + c_a^2 f^a,\nonumber\\
&f^d=c_{a^\prime}^2 f^{a^\prime}\label{ud},
\end{align}
here $s$ represents the scalar diquark, $a$ and $a^\prime$ denote the vector isoscalar diquark $a(ud)$ and the vector isovector diquark $a(uu)$, respectively. $c_s$, $c_a$, and $c_{a^\prime}$ are the model parameters that control the relative weight
of each diquark channel. 

The twist-3 PDF $e$ for the $u$ and $d$ quarks can be constructed from the scalar component $e^s$
and axial-vector diquark ($a$ and $a^\prime$) contributions $e^v$, and the same holds for $g^\perp$. 
For the scalar diquark to $e$ and $g^\perp$, the model results were given as~\cite{Mao:2013waa}
\begin{align}
e^s(x,\bm p_T^2)&=\frac{1}{16\pi^3} \frac{N_s^2(1-x)^2}{(\bm{p}_T^2+L_s^2)^4} \biggr[(1-x)(xM+m)(M+m)-(1+\frac{m}{M})\bm{p}_T^2
-(x+\frac{m}{M})M_s^2\biggr],\nonumber\\
 g^{\perp s}(x,\bm p_T^2)
   &=-\frac{N_s^2(1-x)^2}{32\pi^3}\frac{e_s e_q}{4\pi}\,
 \biggr[\frac{(1-x)\Lambda^2_s+(1+x)M_s^2 -(1-x)M^2}{
 {L_s^2 (\bm p_T^2+L_s^2 )^3}}\biggr].
\end{align}
To compute the quark correlator originating from the axial‑vector diquark, one requires an explicit form for the propagator $d_{\mu\nu}$, since different choices of $d_{\mu\nu}$ will lead to different results.

It has been shown that, by adopting the $d_{\mu\nu}$ form from Ref.~\cite{Bacchetta:plb578}, the model results labeled as Set 2 in Ref.~\cite{Mao:2013waa} provide an optimal description of the general trend of the BSA for inclusive $\pi^+$ SIDIS in the CLAS kinematic region~\cite{CLAS:2021opg}.
In this model, a simplified propagator $d_{\mu\nu}(P-k) = -g_{\mu\nu}$ is adopted for the axial‑vector diquark, and the axial‑vector diquarks are taken to be mass‑degenerate. The relative weight between axial‑vector and scalar diquark contributions is fixed by the SU(4) spin‑flavor symmetry.

Based on the Set 2 spectator model in Ref.~\cite{Mao:2013waa}, the expressions for $e$ and $g^\perp$ from the axial‑vector diquark component were obtained as:
\begin{align}
e^v(x,\bm{p}_T^2)
   &=\frac{N_v^2(1-x)^2}{16\pi^3}
   \frac{1}{(\bm{p}_T^2+L_v^2)^4}
   \biggr[(1-x)(M+m)(x M+m)\nonumber\\
&-(2+\frac{m}{M})\bm{p}_T^2+(1-x)(m^2+xM^2)-(2x+\frac{m}{M})M_v^2\biggr],\nonumber\\
 g^{\perp v}(x,\bm{p}_{T}^2)
  &= \frac{N_v^2(1-x)}{32\pi^3}\frac{e_v e_q}{4\pi}
  \biggl[\frac{1}{L_v^2(\bm p_T^2+L_v^2)^3}\,[(1-x)(xM+m)^2+(1-x)^2(2-x) M^2  \nonumber\\
  &-(x+2)M_v^2-(1-x)L_v^2-x \bm{p}_{T}^2]-\frac{x}{(\bm{p}_{T}^2+L_v^2)^2\bm{p}_{T}^2}\ln\biggr(\frac{\bm{p}_{T}^2+L_v^2}{L_v^2}\biggr)\biggr],
\end{align}
and $L_X^2$ has the form
\begin{align}
L_X^2=(1-x)\Lambda_{X}^2 +x M_{X}^2-x(1-x)M^2, \qquad X=s,v,
\end{align}
where $m$, $M_X$, and $M$ represent the quark, diquark, and nucleon masses, respectively. $N_X$ is the coupling constant
, and $\Lambda_X$ is the cut-off parameter.
The values of the parameters involved in this work are presented in Table~\ref{Tab.1}.
\begin{table}[H]
\centering
\begin{tabular}{|c|c|c|c|c|}
\hline
Diquark &$M_X$ (GeV) & $\Lambda_X$ (GeV) & $c_X^2$ & $N_X^2$ \\
\hline
Scalar $s(ud)$ &0.6 &0.5 &1.5 &6.525 \\
\hline
Axial-vector $a(ud)$ &0.8 &0.5 &0.5 &28.716 \\
\hline
Axial-vector $a'(uu)$ &0.8 &0.5 &1.0 &28.716\\
\hline
\end{tabular}
\caption{Values for the parameters to calculate the twist-3 PDFs $e$ and $g^\perp$, taken from Ref.~\cite{Bacchetta:2003rz}.}
\label{Tab.1}
\end{table}

\subsection{Spectator-model results for the twist-3 FFs
$\widetilde{G}^{\perp}$ and $E$}

In this subsection, we present the spectator-model results
for the twist-3 fragmentation functions
$\widetilde{G}^{\perp}$ and $E$.

For the twist-3 T-odd chiral-even TMD FF
$\widetilde{G}^{\perp}$, we adopt the spectator-model result
 from Ref.~\cite{Yang:2016mxl}, where the
quark-gluon-quark fragmentation correlator was evaluated
by including gluon rescattering at the one-loop level.
The resulting expression reads
\begin{align}
 \tilde{G}^\perp(z,\bm{k}_T^2)& =
 -\frac{C_F\alpha_s g_{q\pi}^2}{(2 \pi)^4(1 - z)}\,\frac{1}{(k^2 - m^2)} \bigg[\big((m-m_s)^2-M_h^2\big)\big{[}z\mathcal{A}+z\mathcal{B}-2I_{2}
+\left(2-\frac{2}{z}\right)\mathcal{C}\big{]}\nonumber\\
&+4z(m^2\mathcal{A}+m(m-m_s)\mathcal{B})
+ (k^2-m^2){[}(z-1)\mathcal{C}-zI_2{]}-zI_1\bigg]. \label{Gtilde}
\end{align}
The functions $\mathcal{A}$, $\mathcal{B}$,
$\mathcal{C}$, and the relevant loop integrals are defined
in Refs.~\cite{Yang:2016mxl,Amrath:2005gv}.
   
Following Ref.~\cite{Yang:2016mxl}, we introduce a Gaussian
form factor at the quark-pion vertex to suppress the
large-$k_T$ contribution,
\begin{align}
g_{q\pi} \rightarrow \frac{g_{q\pi}}{z}
\exp\left(-\frac{k^2}{\Lambda^2}\right),
\quad
\Lambda^2 = \lambda^2 z^\alpha(1-z)^\beta,
\label{eq:g}
\end{align}
where $\lambda$, $\alpha$, and $\beta$ are the model
parameters. Following the same prescription as in
Ref.~\cite{Yang:2016mxl}, the form factors in the one-loop
calculation are taken to depend only on the virtuality
of the fragmenting quark,
\begin{align}
k^2 = \frac{z\bm{k}_T^2+m_s^2}{1-z}+\frac{M_h^2}{z}.
\end{align}

The fragmentation function $E(z,\bm{k}_T^2)$ can be obtained from the following trace
\begin{align}
E(z,\bm{k}_T^2)=\frac{P_h^-}{M_h} \frac{1}{2} \mathrm{Tr}[\Delta(z,k_T) \cdot I],
\label{eq:E_projection}
\end{align}
here $I$ is the identity matrix.
Following Ref.~\cite{Bacchetta:2007wc}, the transverse-momentum-dependent fragmentation quark-quark correlator is defined as
\begin{align}
\Delta(z,k_T)
&= \frac{1}{2z}\int dk^{+}\,\Delta(k,P_h)  \nonumber   \\
&= \frac{1}{2z}\sum_X
\int \frac{d\xi^{+}\,d^{2}\xi_T}{(2\pi)^3}
e^{ik\cdot\xi}
\langle 0|
\mathcal{U}^{n_+}_{(+\infty,\xi)}
\psi(\xi)
|h,X\rangle  \nonumber  \\
&\quad\times
\langle h,X|
\bar{\psi}(0)
\mathcal{U}^{n_+}_{(0,+\infty)}
|0\rangle
\bigg|_{\xi^{-}=0},
\label{eq:fragmentation_correlator}
\end{align}
with $k^-=P_h^-/z$, where $z$ denotes the light-cone momentum fraction carried by the produced hadron. Here, $\psi$ and $\bar{\psi}$ are the quark fields, $\mathcal{U}$ denotes the Wilson line, and the sum over $X$ represents all unobserved final states.
In the spectator model, we consider the fragmentation process $q(k)\to\pi(P_h)+q_s(k-P_h)$, where $k$, $P_h$, and $k-P_h$ denote the four-momenta of the fragmenting quark, the produced pion, and the spectator quark, respectively. Their masses are denoted by $m$, $M_h$, and $m_s$, respectively. The pion-quark interaction is described by a pseudoscalar coupling $ig_{q\pi}\gamma_5$, where $g_{q\pi}$ is the effective coupling constant.
At tree level, the fragmentation correlator for the process $u\to\pi^+$ is given by~\cite{Bacchetta:2007wc}
\begin{align}
\Delta(z, k_T) = \frac{2g_{q\pi}^2}{32\pi^3} \frac{(\slashed{k}+m)(\slashed{k}-\slashed{P}_h-m_s)(\slashed{k}+m)}{(1-z)P_h^-(k^2-m^2)^2},\label{eq:k2}
\end{align}
which follows from the on-shell condition
$(k-P_h)^2=m_s^2$ for the spectator quark.

Using the on-shell relation
$k\cdot P_h=(k^2+M_h^2-m_s^2)/2$, together with Eqs.~\eqref{eq:E_projection} and~\eqref{eq:k2}, 
the fragmentation function can be written as
\begin{align}
E(z,\bm{k}_T^2)&= \frac{P_h^-}{M_h}\frac{1}{2} \frac{2g_{q\pi}^2}{32\pi^3} \cdot \frac{1}{(1-z) P_h^- (k^2 - m^2)^2}\times \mathrm{Tr}\Bigg[ (\slashed{k} + m)(\slashed{k} - \slashed{P}_h - m_s)(\slashed{k} + m) \Bigg] \nonumber \\
&= \frac{g_{q\pi}^2}{8\pi^3M_hz^3(k_T^2+L^2)^2}\Bigg[z^2(m-m_s)k_T^2+(zm-m+m_s)(zmm_s-zm_s^2+zM_h^2-M_h^2)\Bigg],
\end{align}
where $L^2$ is defined as 
\begin{align}
L^2=\frac{(1-z)}{z^2}M_h^2+m^2+\frac{m_s^2-m^2}{z}.
\end{align}
The integrated fragmentation function is defined as
\begin{align}
E(z) =z^2\pi\int_{0}^{\infty}d\bm{k}_T^2\,E(z,\bm{k}_T^2).
\label{eq:integrated E(z)}
\end{align}
We apply a Gaussian form factor given by Eq.~(\ref{eq:g}).
With the chosen form factor, the integration in Eq.~(\ref{eq:integrated E(z)}) can be carried out analytically and yields:
\begin{align}
E(z) &=\frac{g_{q\pi}^2}{8\pi^2}\,\frac{1}{z^3L^2M_h}\exp(-\frac{2m^2}{\Lambda^2})\bigg[z(1-z)m((m-m_s)^2-M^2_h)\exp(-\frac{2zL^2}{(1-z)\Lambda^2}) \nonumber    \\
& +\frac{L^2}{\Lambda^2}z^2(\Lambda^2(m-m_s)-2m((m_s-m)^2-M^2_h))\Gamma(0,\frac{2zL^2}{(1-z)\Lambda^2})\bigg],
\label{eq:Ez}
\end{align}
where the incomplete gamma function is 
\begin{align}
\Gamma(0, z) \equiv \int_{z}^{\infty} \frac{e^{-t}}{t} \, \mathrm{d}t.
\end{align}
The parameters of the model are $\lambda,\alpha,\beta$, together with the mass of the spectator $m_s$, the mass of the initial quark $m$ and the hadron mass $M_h$. 
The values of the parameters of twist-3 FFs $\tilde{G}^{\perp }$ and $E$ are presented in Table~\ref{Tab.2}.
\begin{table}[H]
\centering
\begin{tabular}{|c|c|c|c|c|c|}
\hline
$\lambda$ &$\alpha$ & $\beta$  & $g_{q\pi}$ & $m$ & $m_s$ \\
\hline
2.18 GeV &0.5(fixed) &0(fixed) &5.09 &0.3(fixed) &0.53\\
\hline
\end{tabular}
\caption{Values for the parameters to calculate the twist-3 FFs $\tilde{G}^{\perp }$ and $E$, taken from Refs.~\cite{Lu:2015wja, Yang:2016mxl}.}
\label{Tab.2}
\end{table}

The twist-3 fragmentation function $\widetilde{E}(z)$ arising from quark-gluon-quark is related to the twist-3 fragmentation function $E(z)$ as
\[\frac{E}{z}=\frac{\widetilde{E}}{z}+\frac{m}{M_h}D_1,\]
where $m$ is the current quark mass, which is much smaller than the hadron mass $M_h$. Thus, 
we adopt the simplifying assumption
$\widetilde{E}(z) \approx E(z)$ with \(E(z)\) given in Eq.~(\ref{eq:Ez}) in the phenomenological
analysis.

\subsection{Numerical estimate of the $F^{\sin\phi_h}_{LU}/F_{UU}$}
Based on the formalism established above, we numerically estimate $F^{\sin\phi_h}_{LU}/F_{UU}$ related to the $\sin \phi_h$ azimuthal asymmetry
of the $\pi^+$ production in the SIDIS process with longitudinally polarized electron beam scattering off an unpolarized
proton target.
We present our calculation in the kinematical regions of CLAS, taking into account $e H^\perp_1$, $g^\perp D_1$, $f_1 \tilde{G}^{\perp }$, and $h_1^{\perp } \tilde{E}$ terms.
We adopt the following kinematical cuts for CLAS~\cite{CLAS:2021opg}:
\begin{align}
&0.13<x<0.52,\quad 0.17<z<0.7,\quad P_{hT}<0.85~\mathrm{GeV},\nonumber    \\
&y<0.75,\quad Q^{2}>1~\mathrm{GeV}^2,\quad    W^2>4~\mathrm{GeV}^2,\quad s=20.8~\mathrm{GeV}^2.
\end{align}

\begin{figure}[H]
 \setlength{\abovecaptionskip}{0.01cm}
  \centering
  \includegraphics[width=0.325\columnwidth]{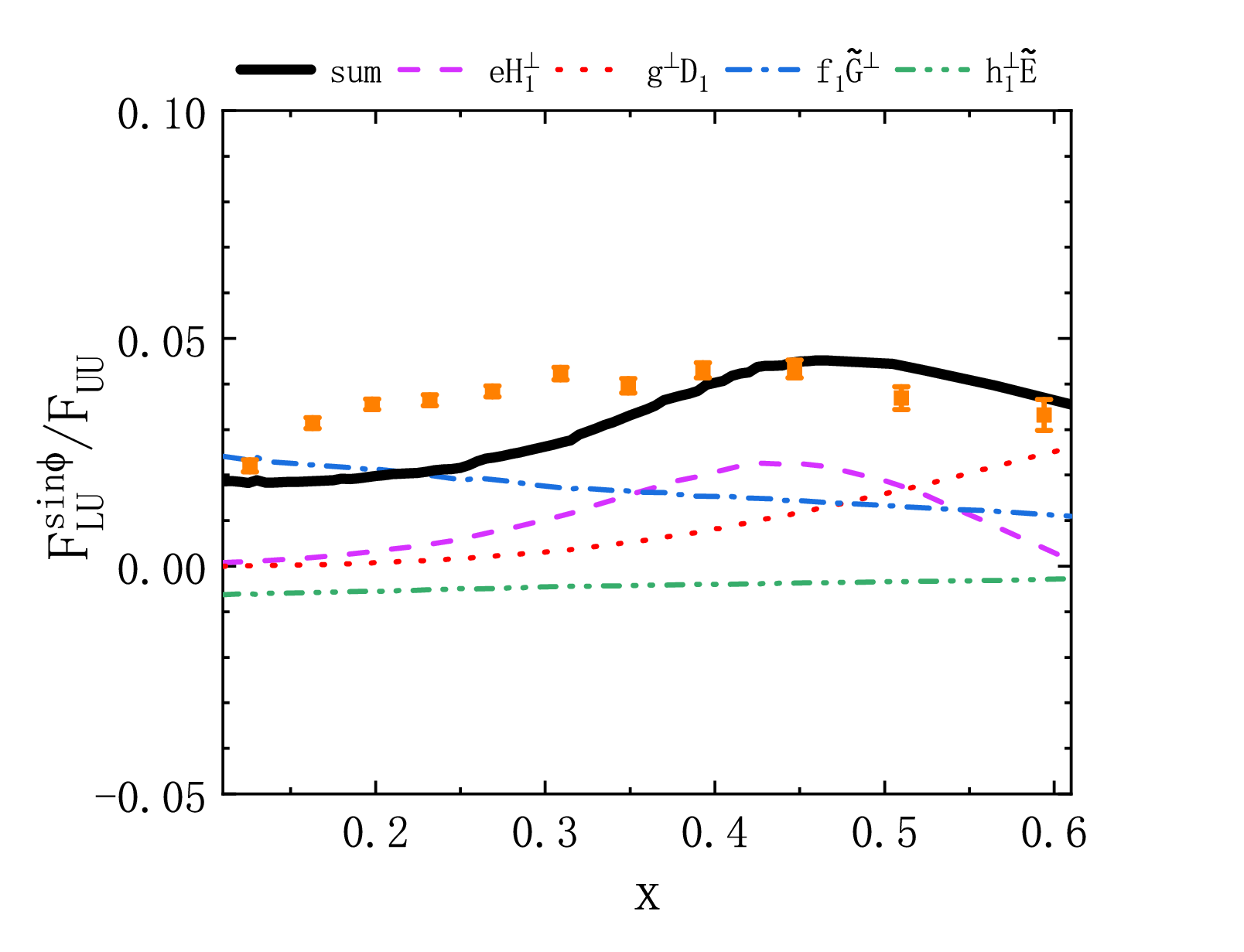}
  \includegraphics[width=0.325\columnwidth]{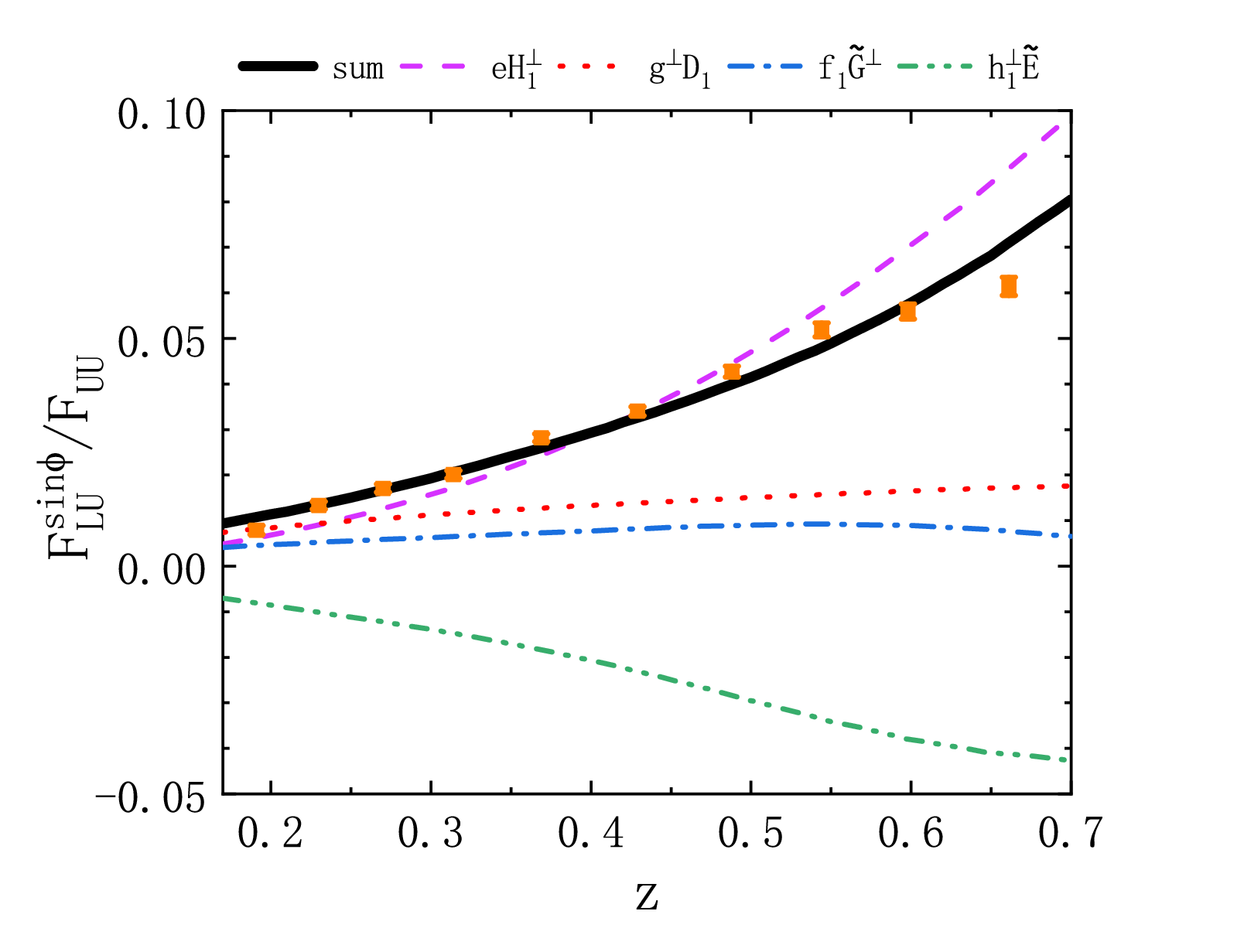}
  \includegraphics[width=0.325\columnwidth]{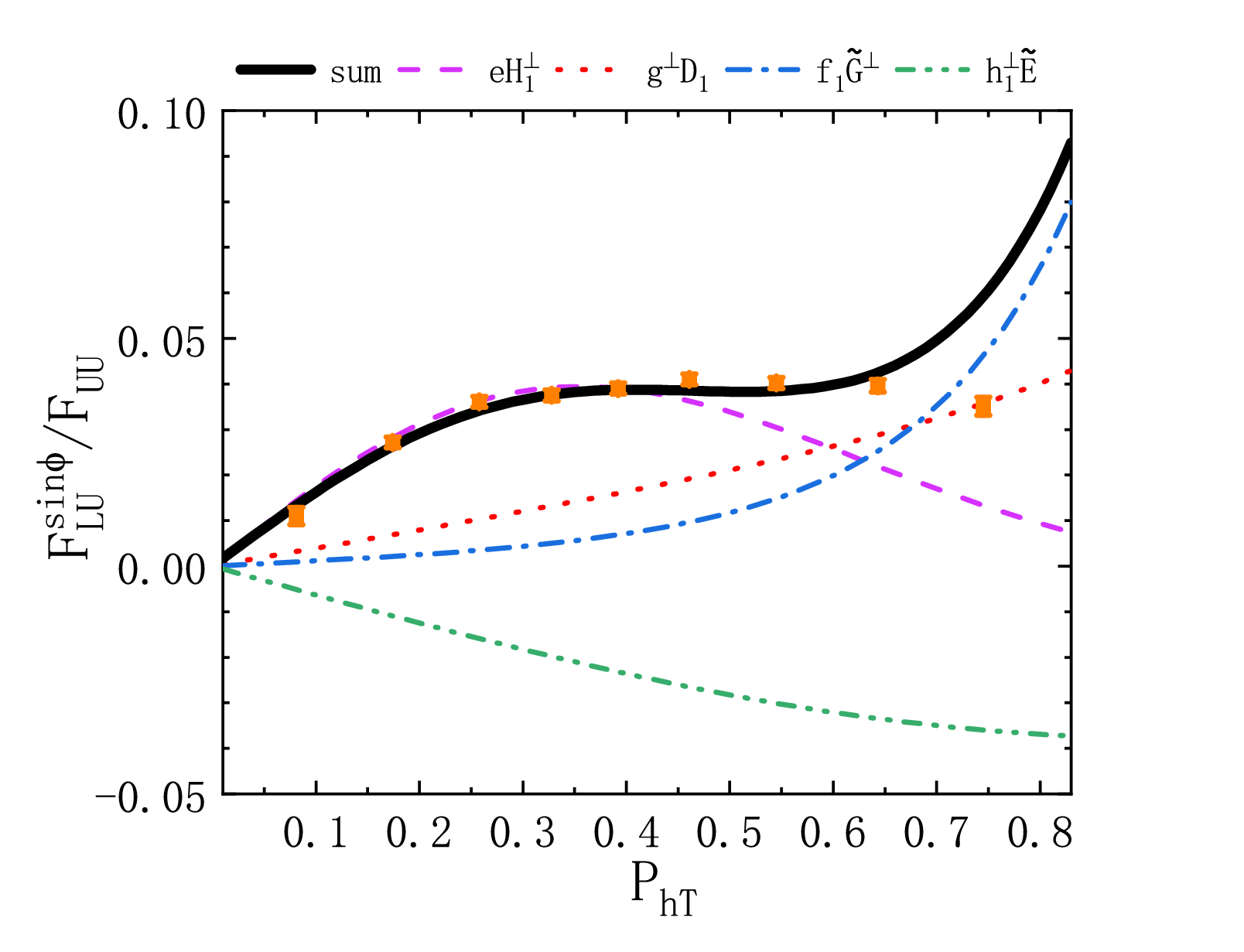}
   \caption{The $F^{\sin\phi_h}_{LU}/F_{UU}$ as a function of $x$, $z$ and $P_{hT}$. The contribution from $e H^\perp_1$, $g^\perp D_1$, $f_1 \tilde{G}^{\perp }$, $h_1^{\perp } \tilde{E}$ and the sum are shown by the dashed, dotted, dash-dotted, dash-dot-dotted and solid lines, respectively. The full squares with error bars show the CLAS data~\cite{CLAS:2021opg} for comparison.}
  \label{fig:sum}
\end{figure}

\begin{figure}
\setlength{\abovecaptionskip}{0.01cm}
  \centering
  \includegraphics[width=0.325\columnwidth]{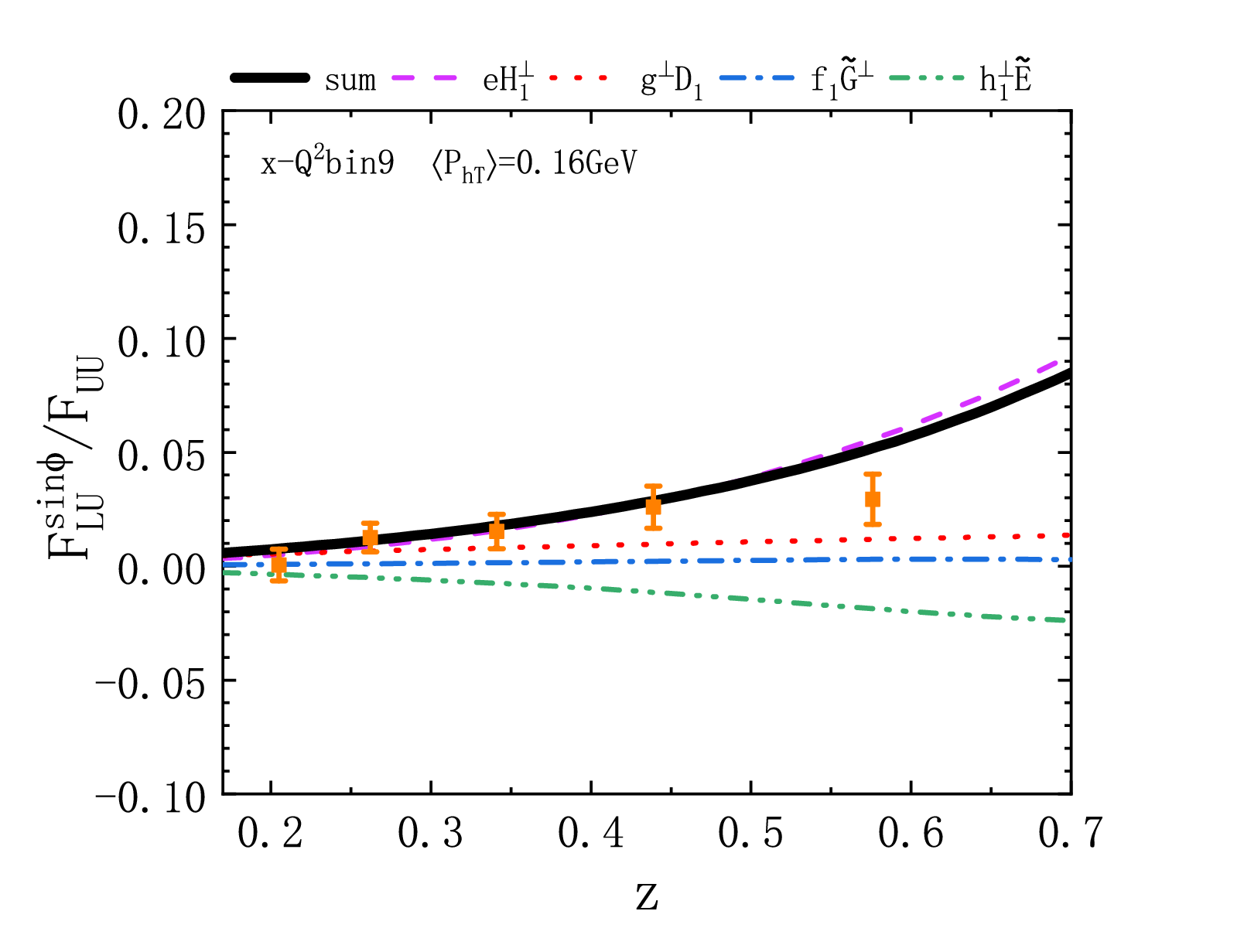}
  \includegraphics[width=0.325\columnwidth]{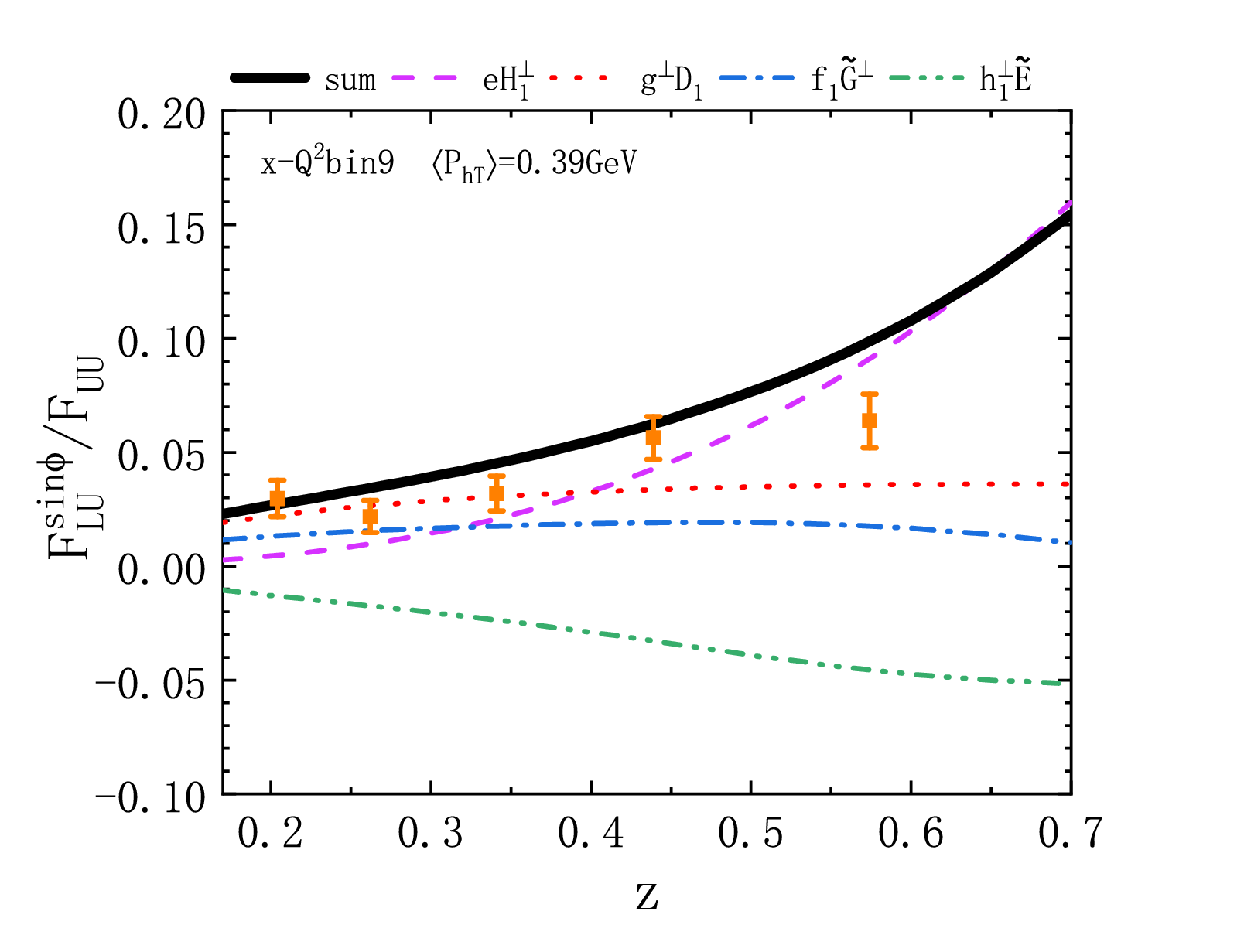}
  \includegraphics[width=0.325\columnwidth]{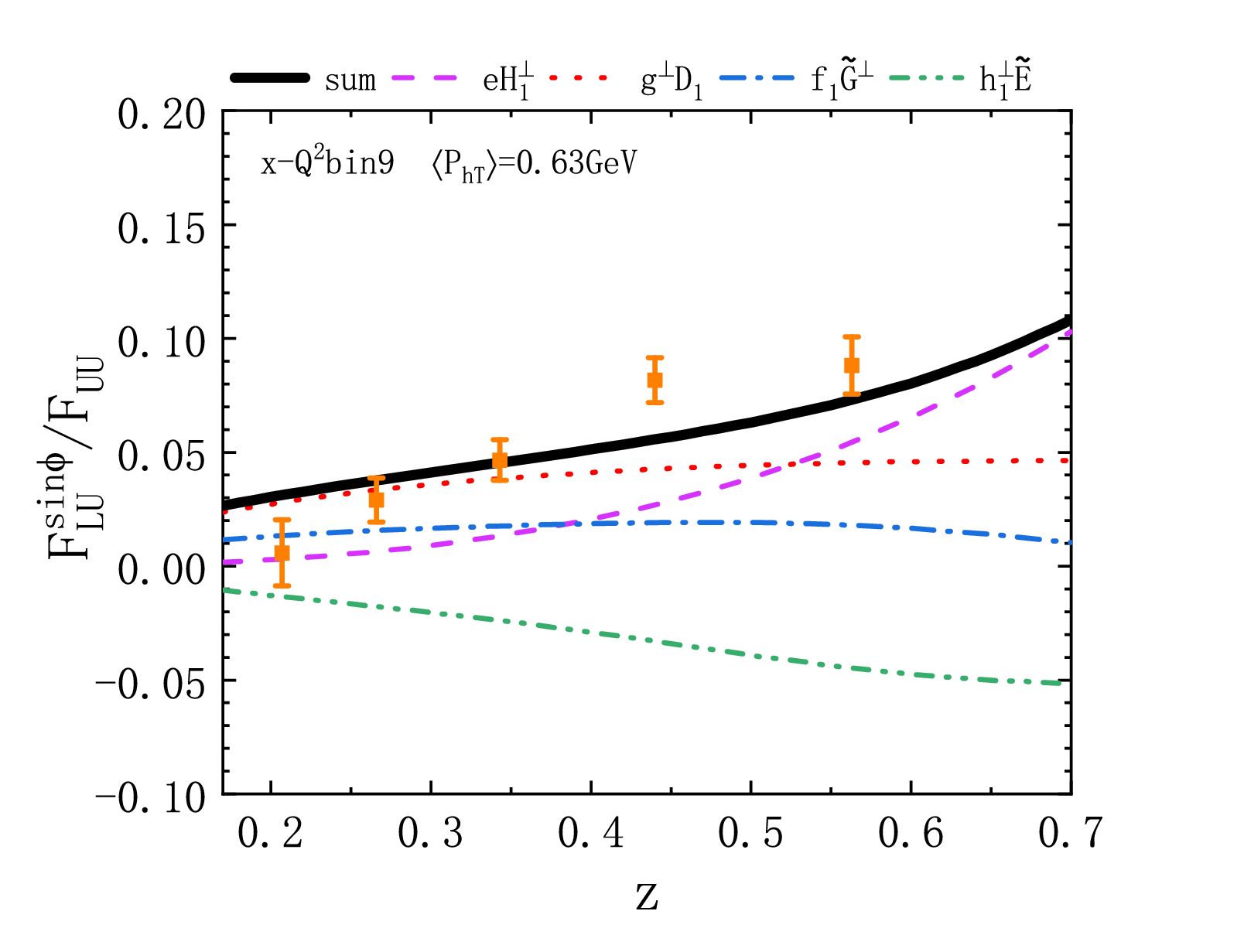}
  \includegraphics[width=0.325\columnwidth]{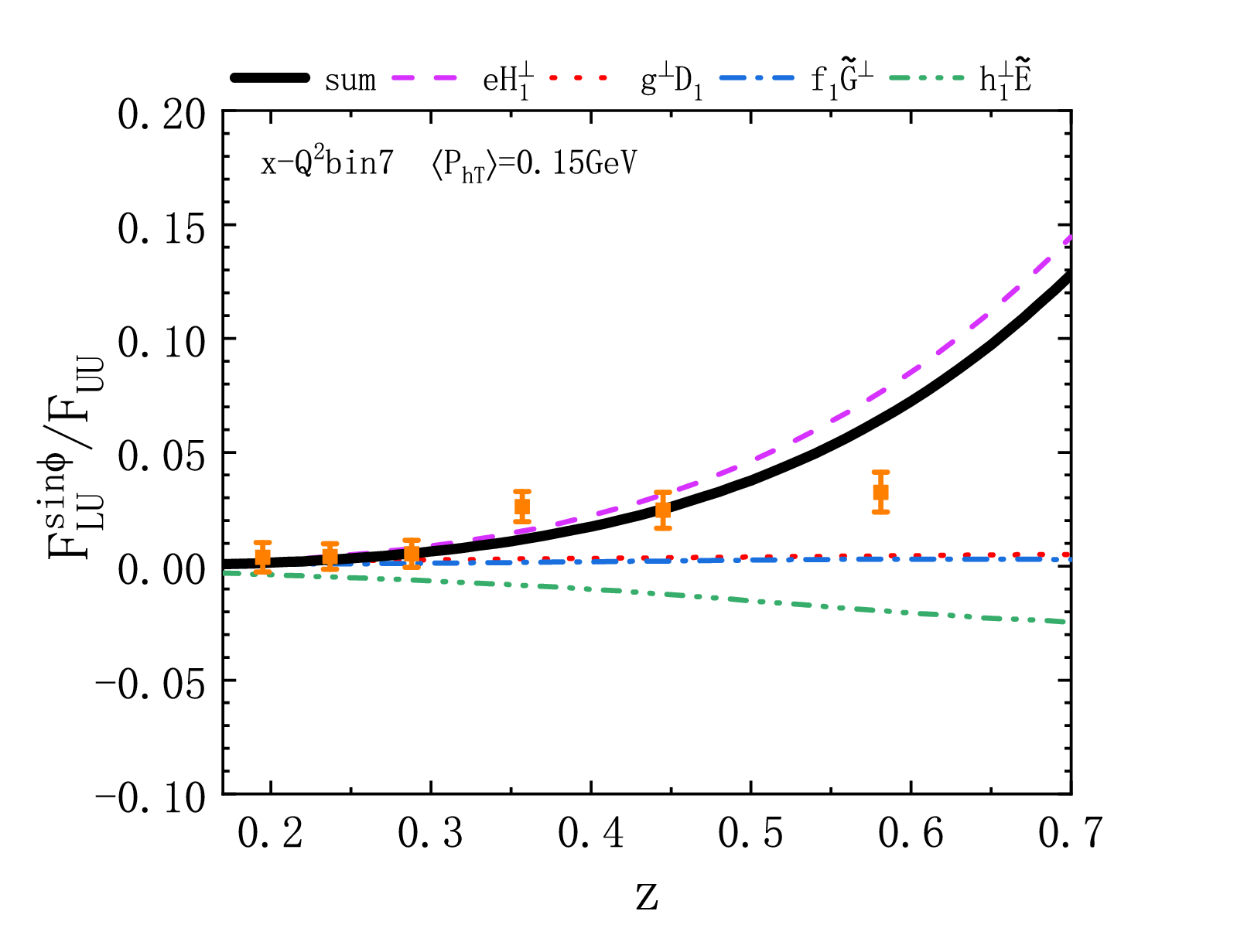}
  \includegraphics[width=0.325\columnwidth]{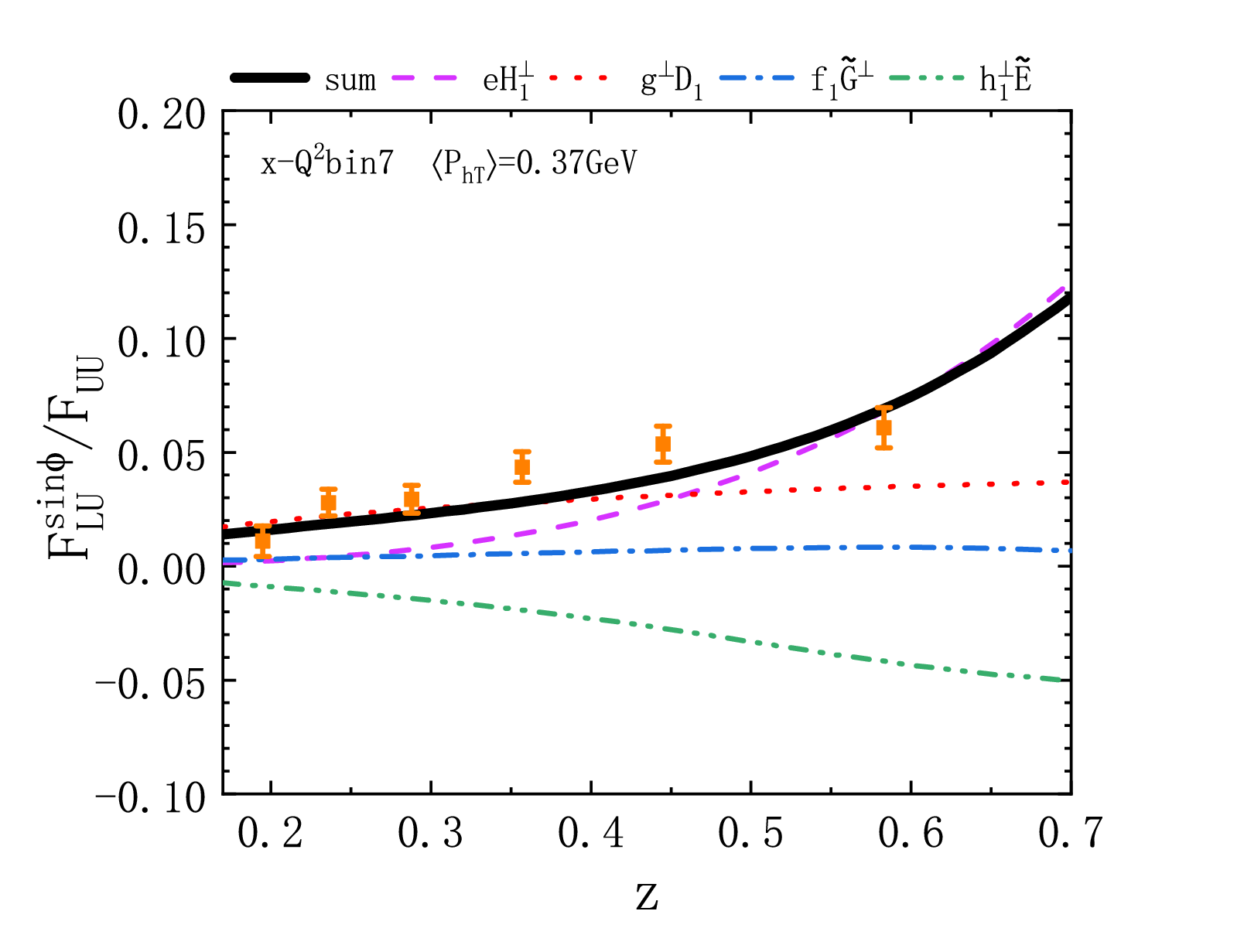}
  \includegraphics[width=0.325\columnwidth]{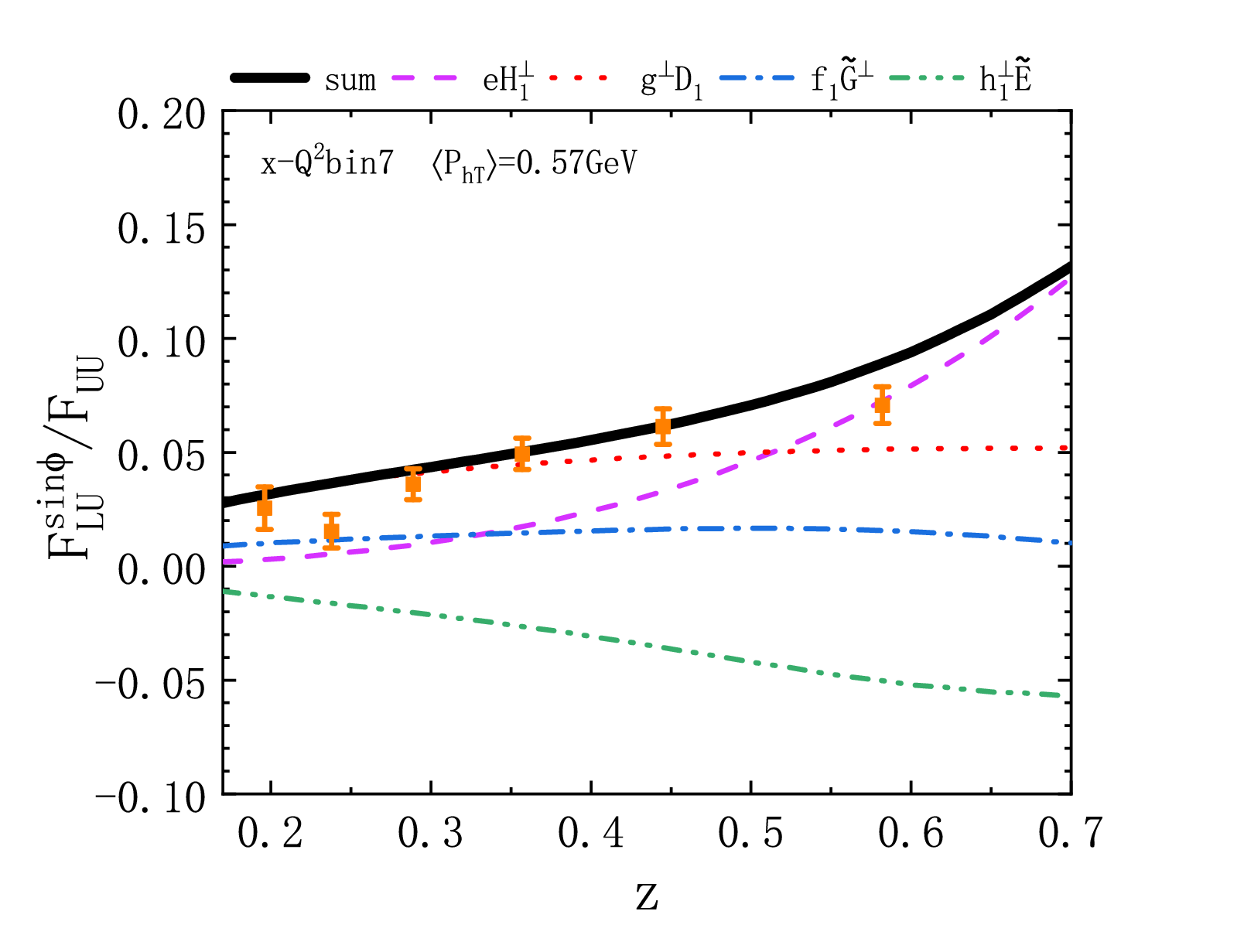}
  \includegraphics[width=0.325\columnwidth]{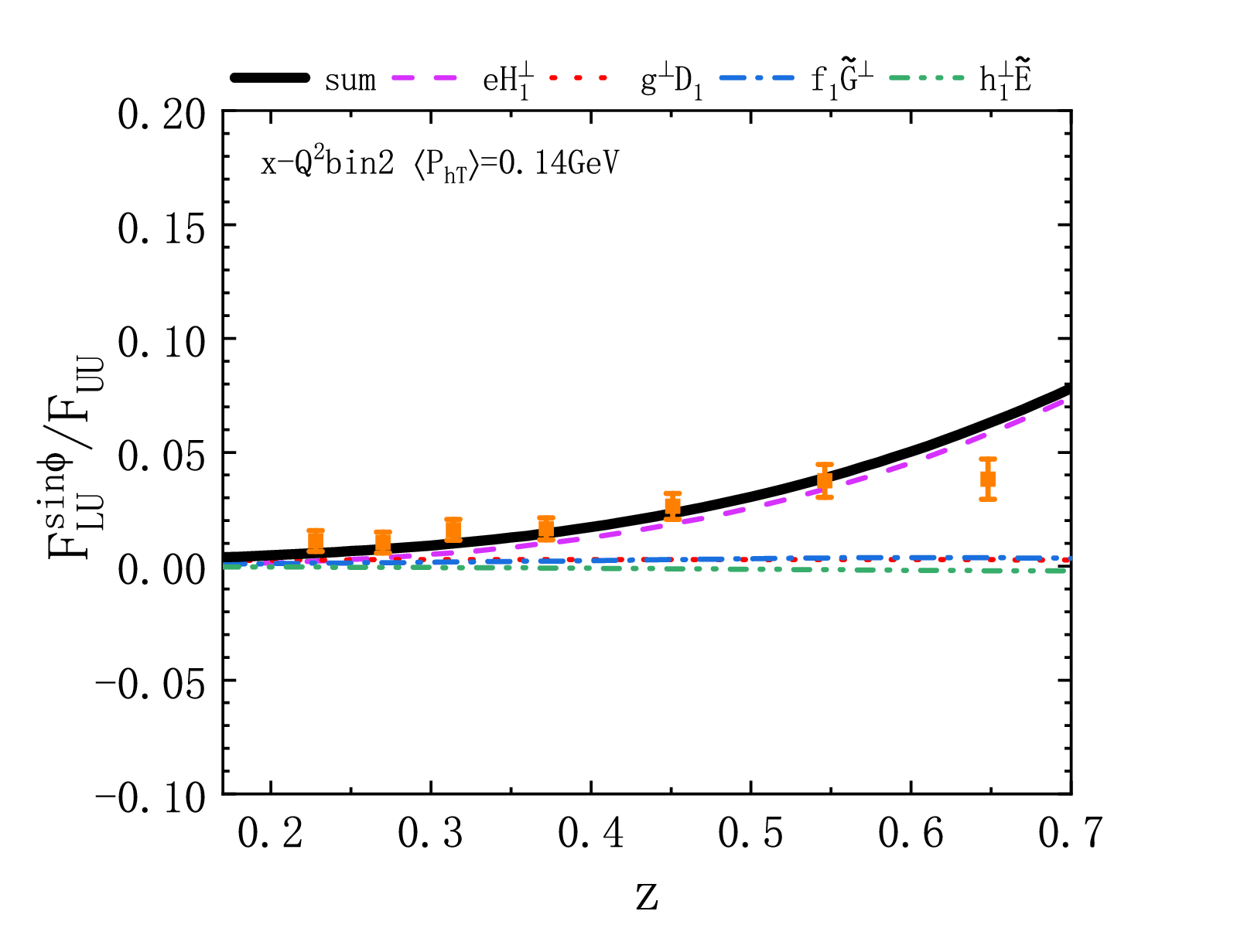}
  \includegraphics[width=0.325\columnwidth]{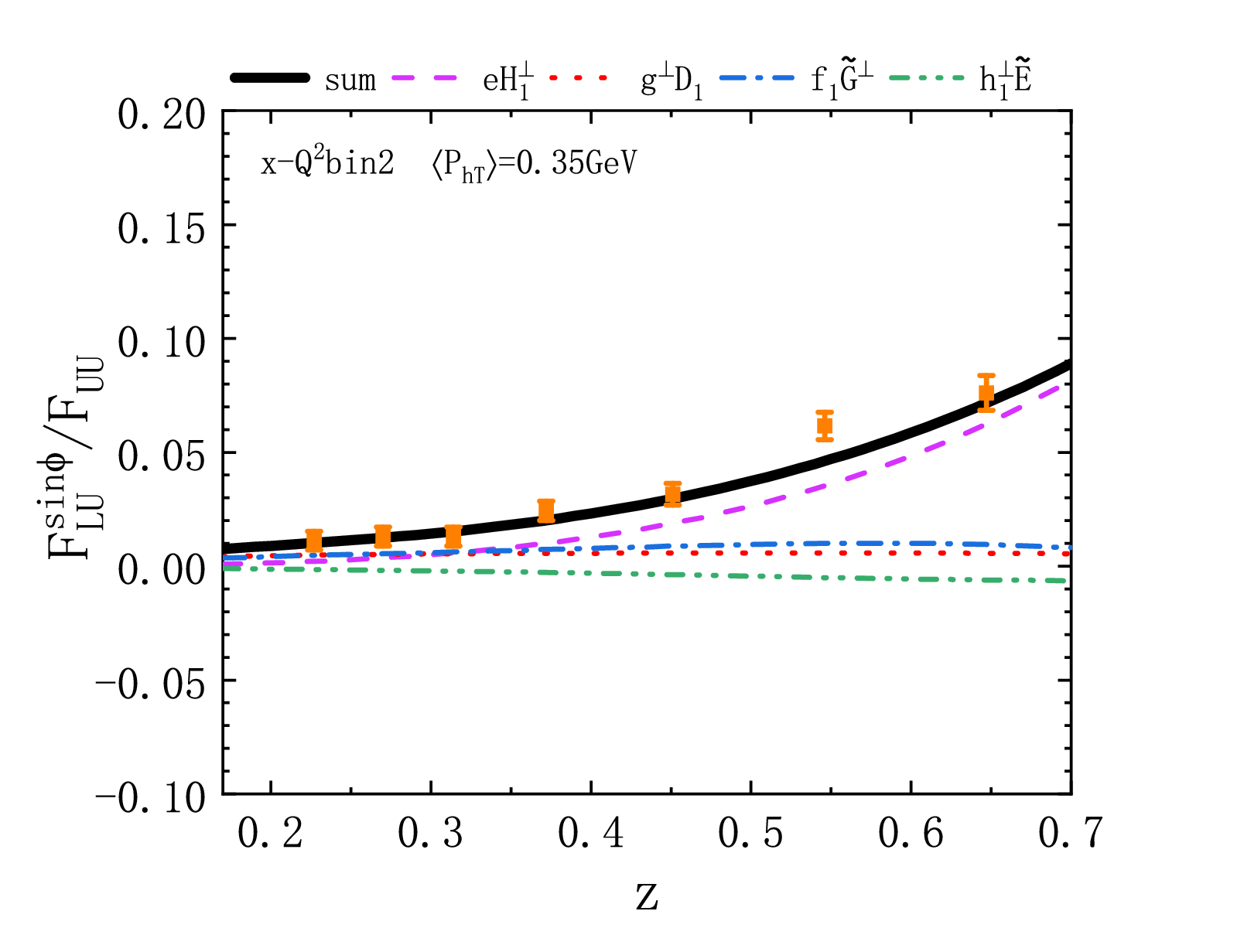}
  \includegraphics[width=0.325\columnwidth]{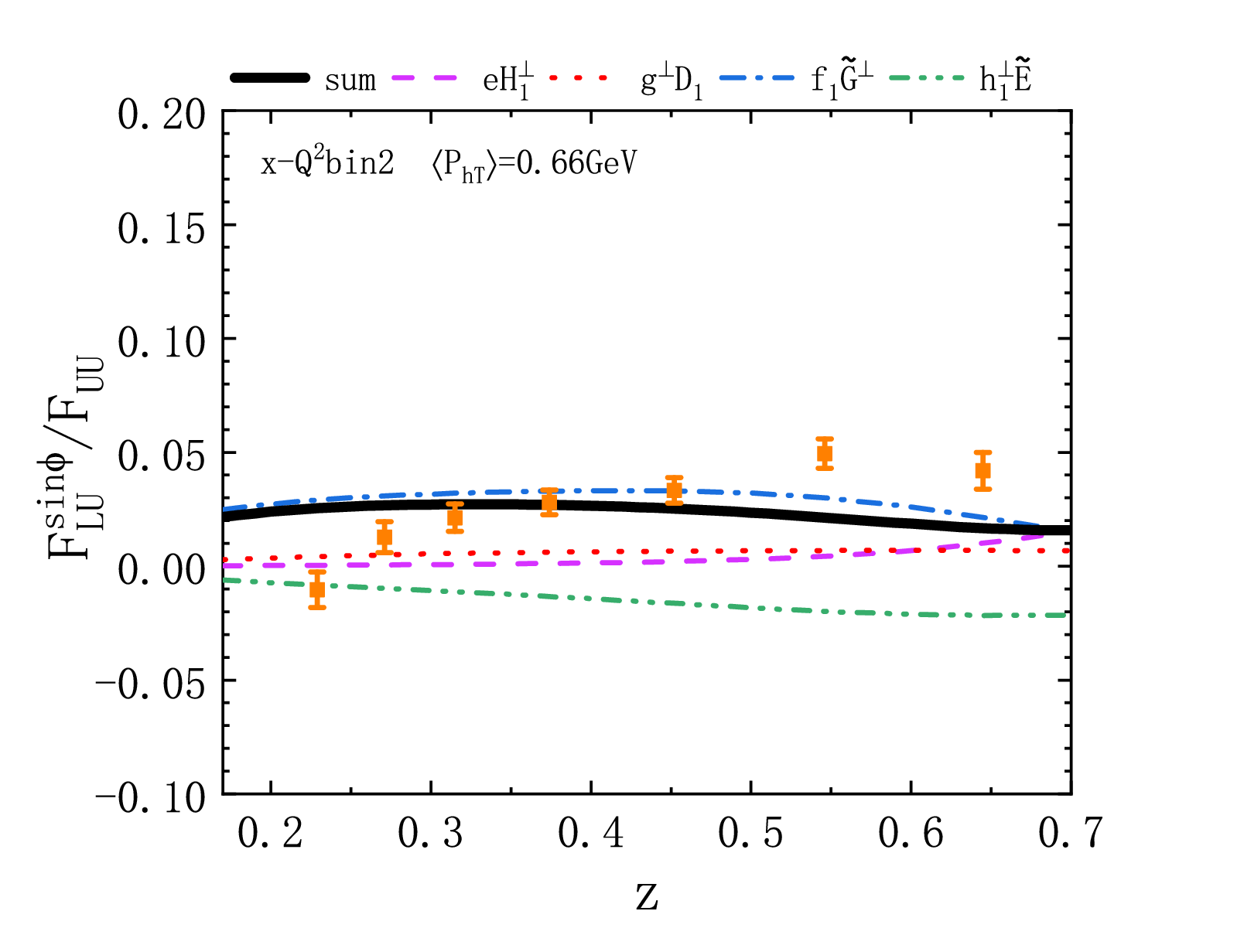}
  \includegraphics[width=0.325\columnwidth]{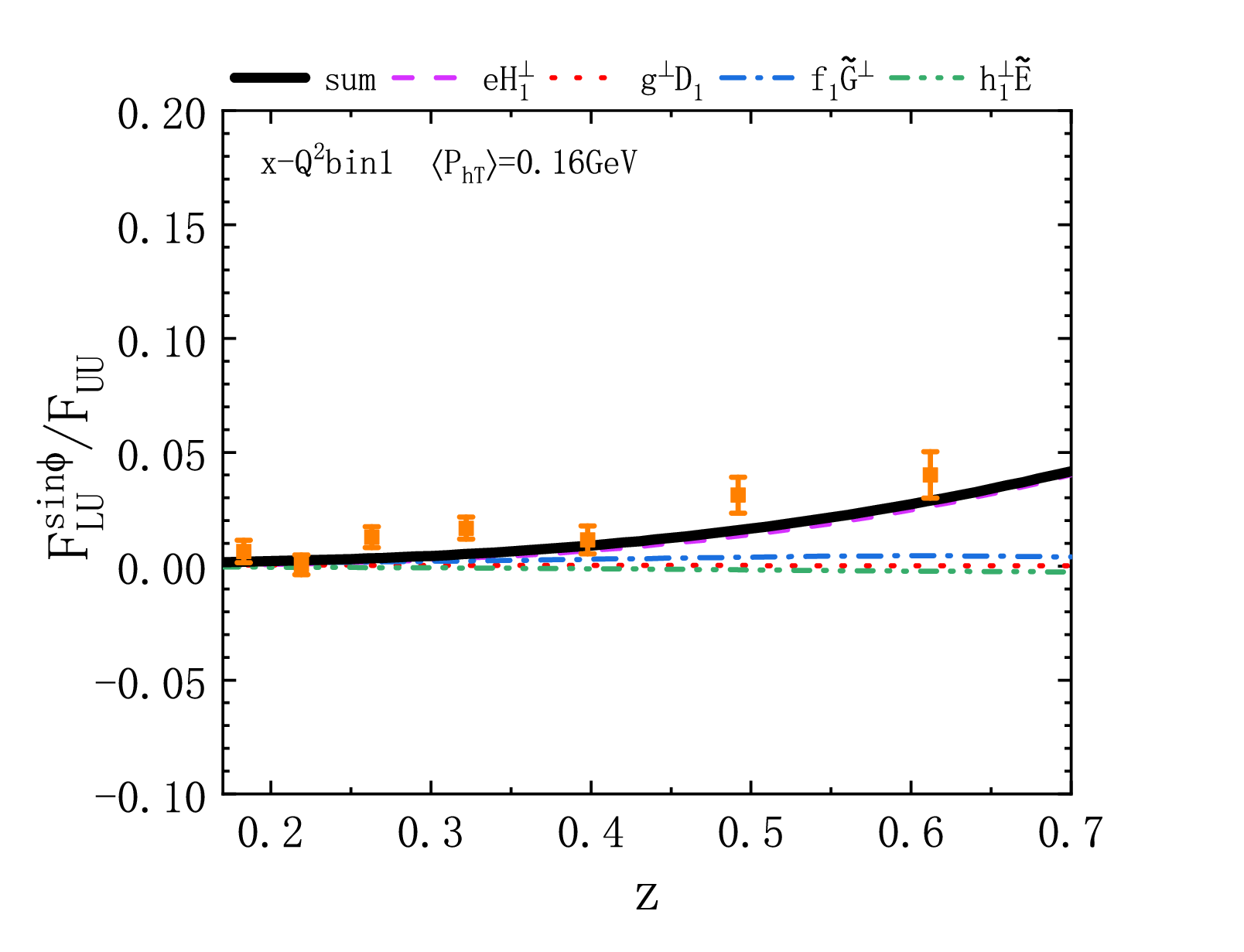}
  \includegraphics[width=0.325\columnwidth]{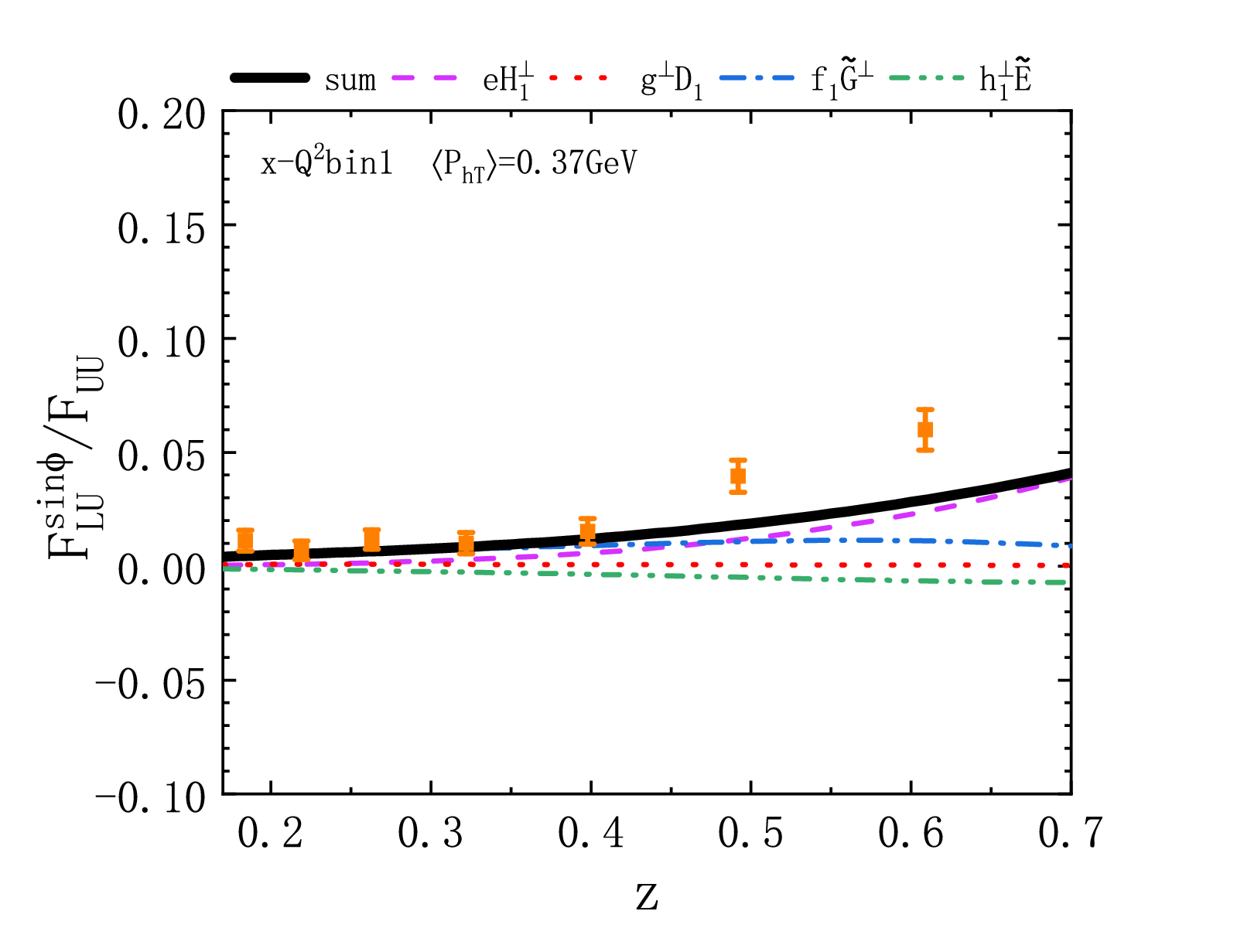}
  \includegraphics[width=0.325\columnwidth]{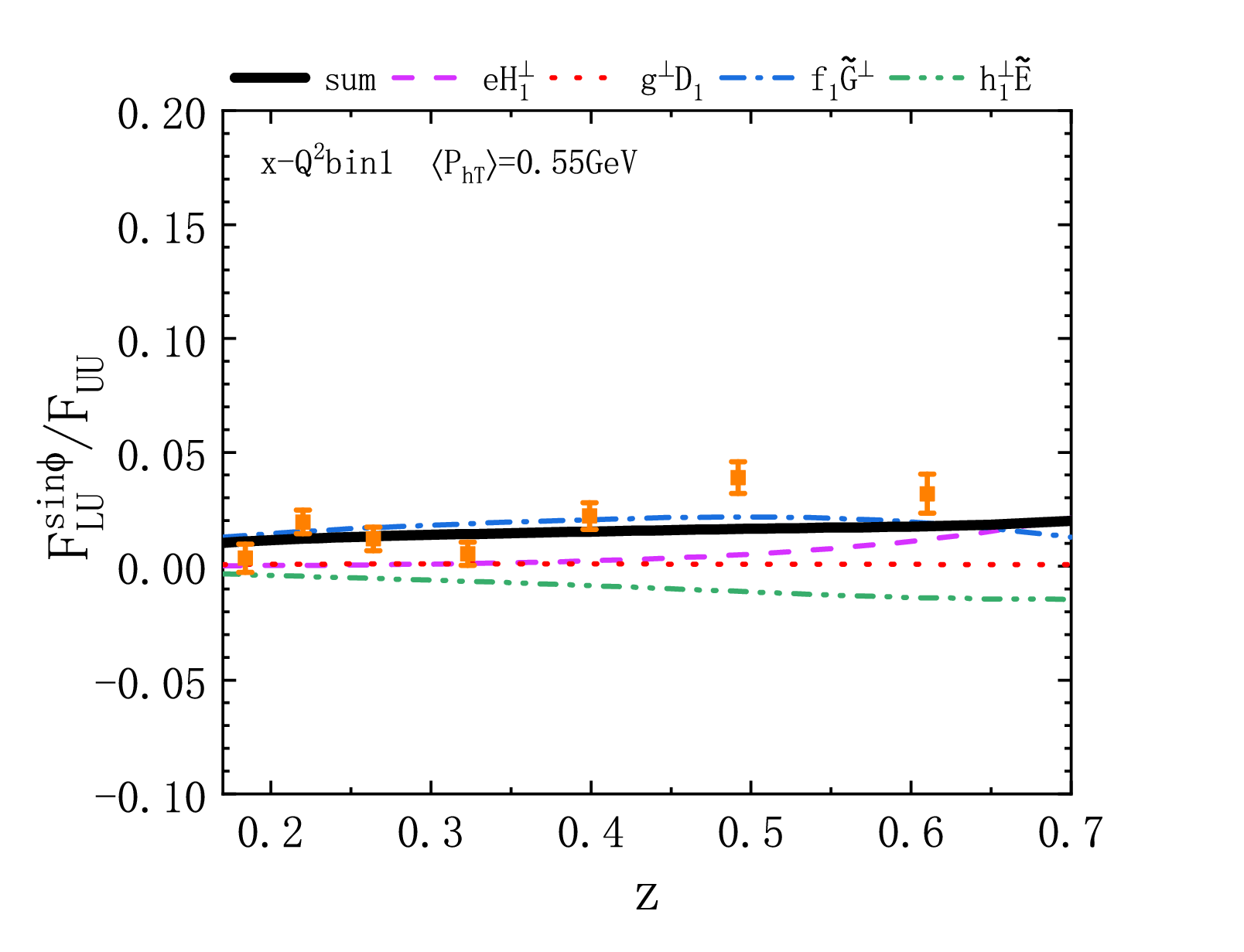}
   \caption{$z$ dependence of $F^{\sin\phi}_{LU}/F_{UU}$ for increasing $P_{hT}$ bins (left to right) and for different $Q^{2}$-$x_{B}$ bins (bin 1: $\left\langle Q^{2}\right\rangle$ = 1.71 GeV$^{2}$, $\left\langle x\right\rangle$ = 0.13, bin 2: $\left\langle Q^{2}\right\rangle$ = 2.02 GeV$^{2}$, $\left\langle x\right\rangle$ = 0.19, bin 7: $\left\langle Q^{2}\right\rangle$ = 4.89 GeV$^{2}$, $\left\langle x\right\rangle$ = 0.39, bin 9: $\left\langle Q^{2}\right\rangle$ = 6.55 GeV$^{2}$, $\left\langle x\right\rangle$ = 0.52). The contribution from $e  H^\perp_1$, $g^\perp D_1$, $f_1 \tilde{G}^{\perp }$, $h_1^{\perp } \tilde{E}$ and the sum are shown by the dashed, dotted, dash-dotted, dash-dot-dotted and solid lines, respectively. The full squares with error bars show the CLAS data~\cite{CLAS:2021opg} for comparison.} 
  \label{fig:z}
\end{figure}

\begin{figure}
\setlength{\abovecaptionskip}{0.01cm}
  \centering
  \includegraphics[width=0.325\columnwidth]{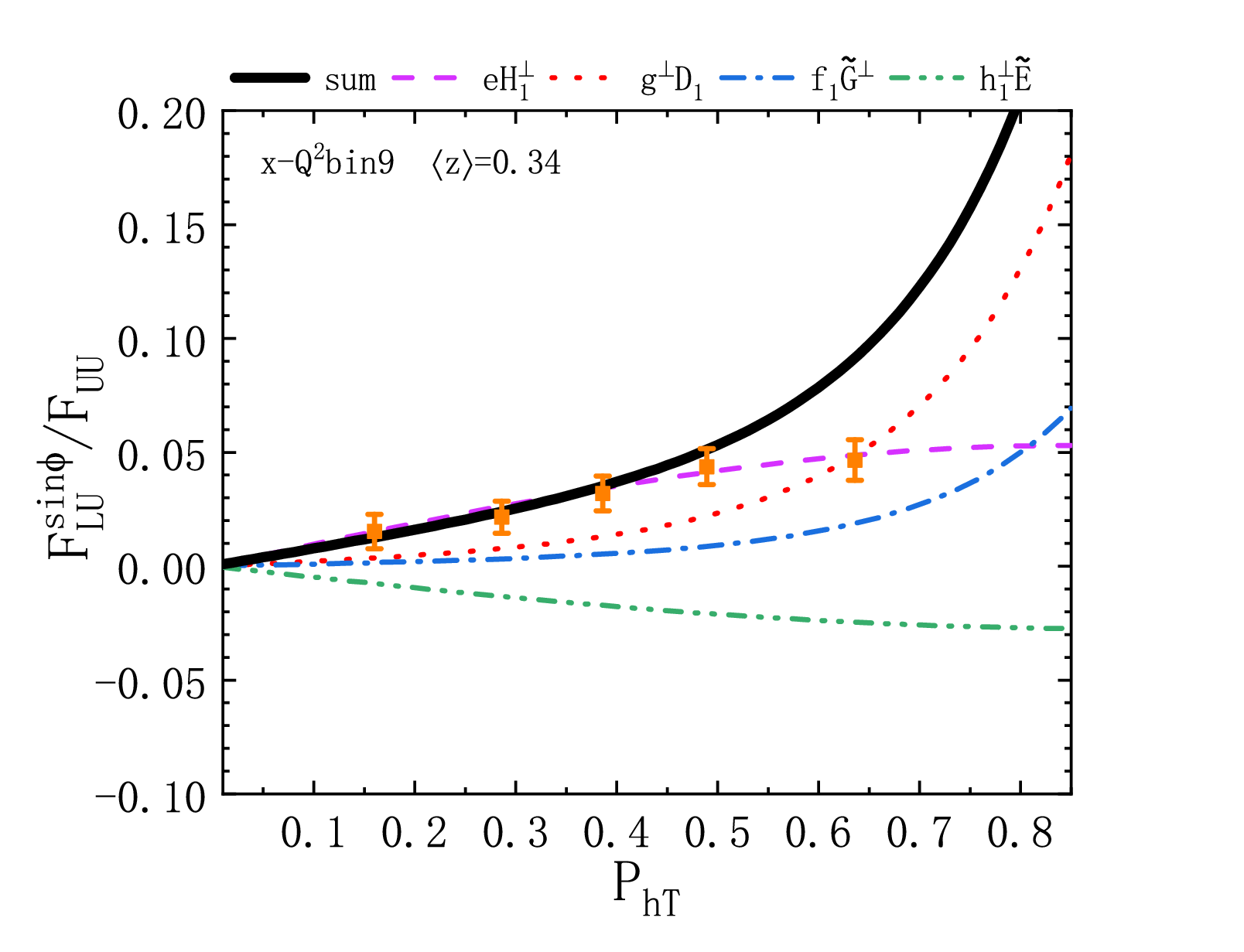}
  \includegraphics[width=0.325\columnwidth]{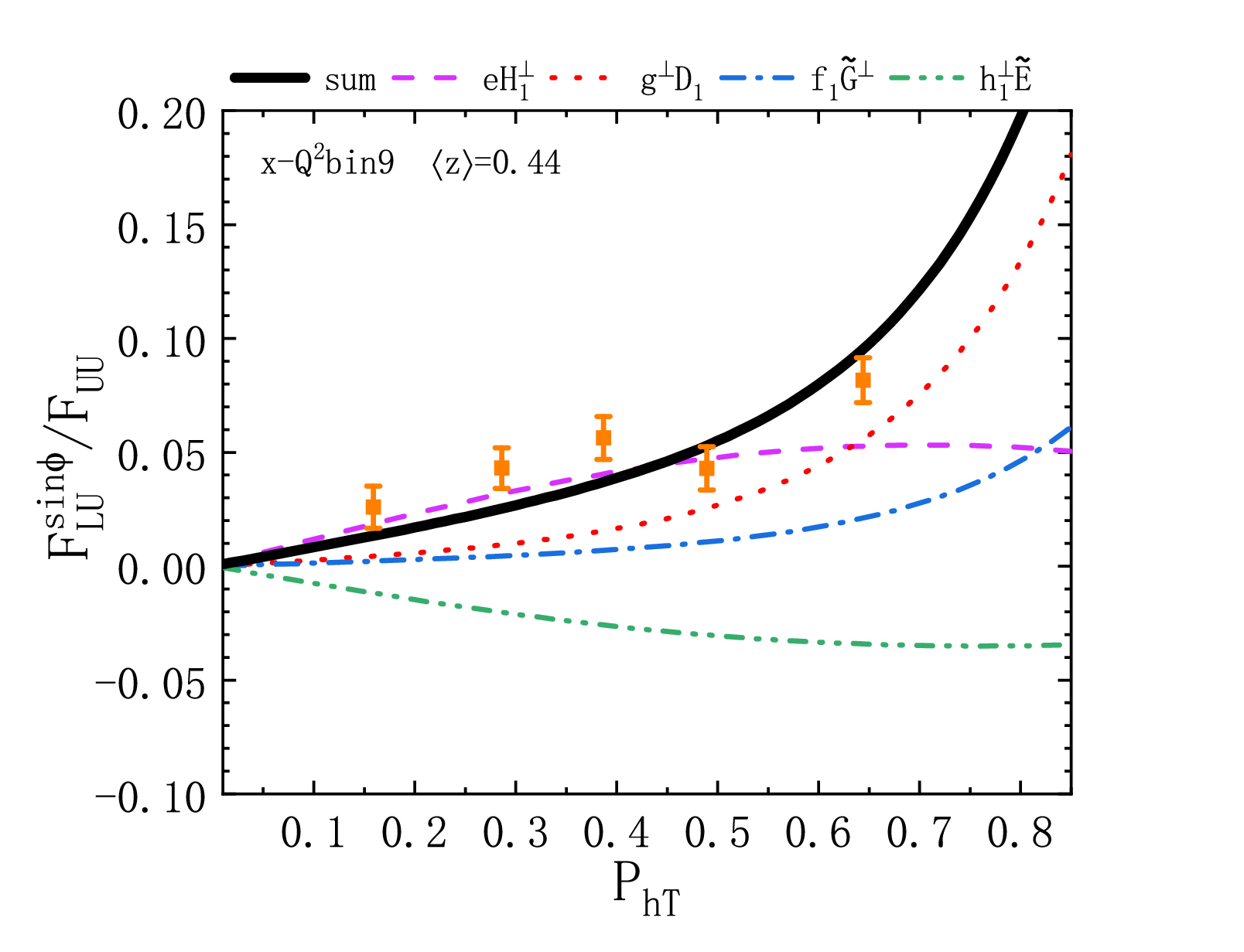}
  \includegraphics[width=0.325\columnwidth]{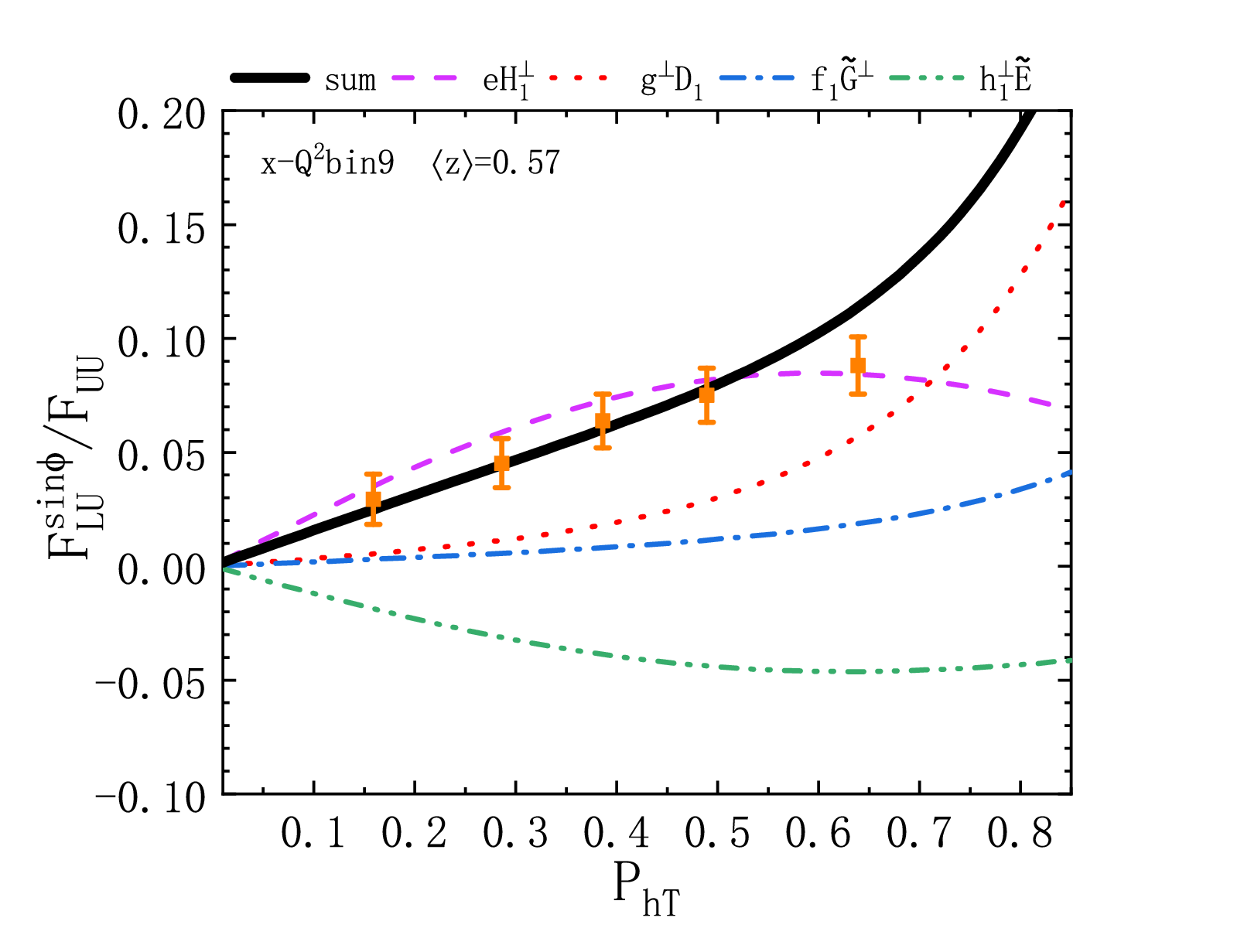}
  \includegraphics[width=0.325\columnwidth]{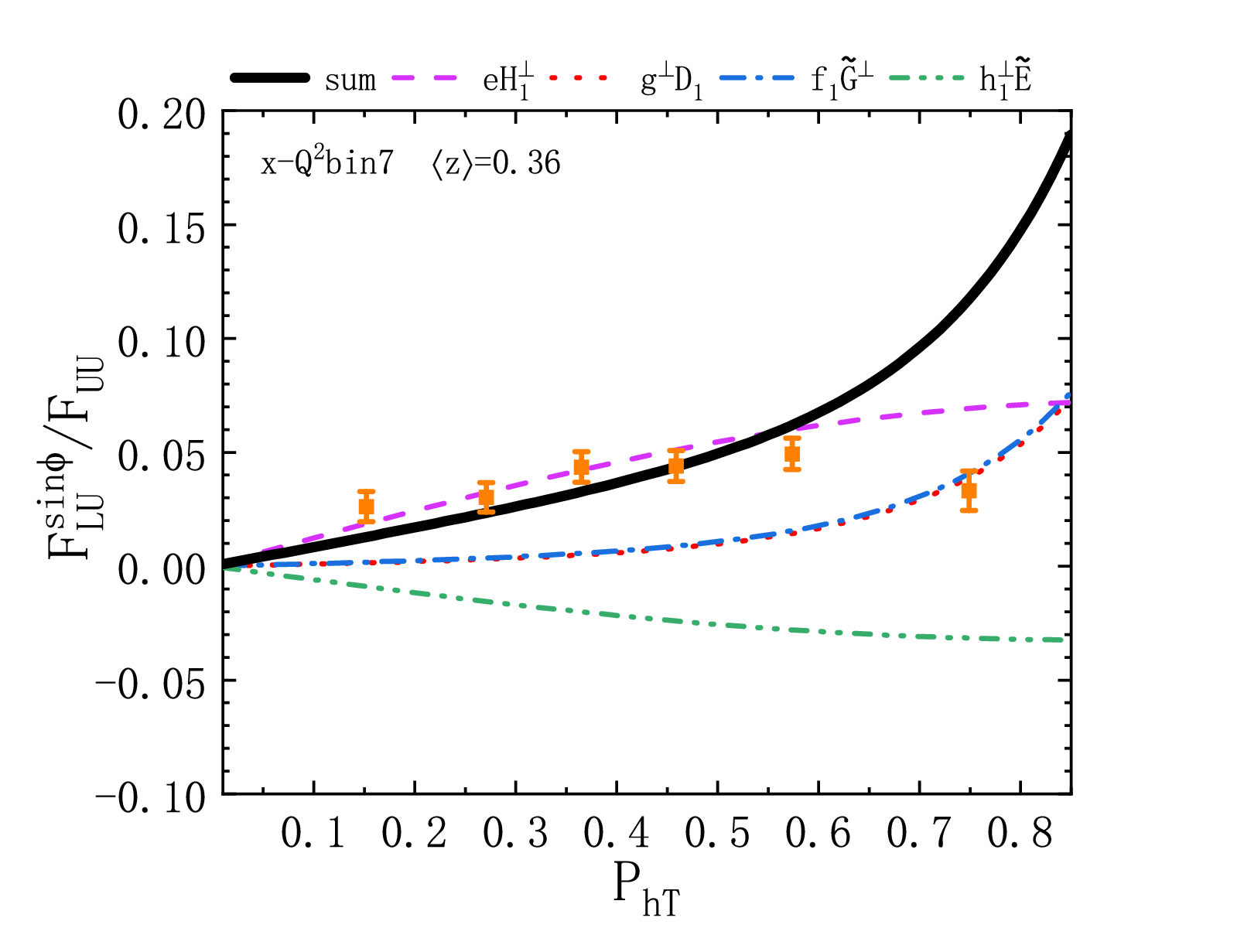}
  \includegraphics[width=0.325\columnwidth]{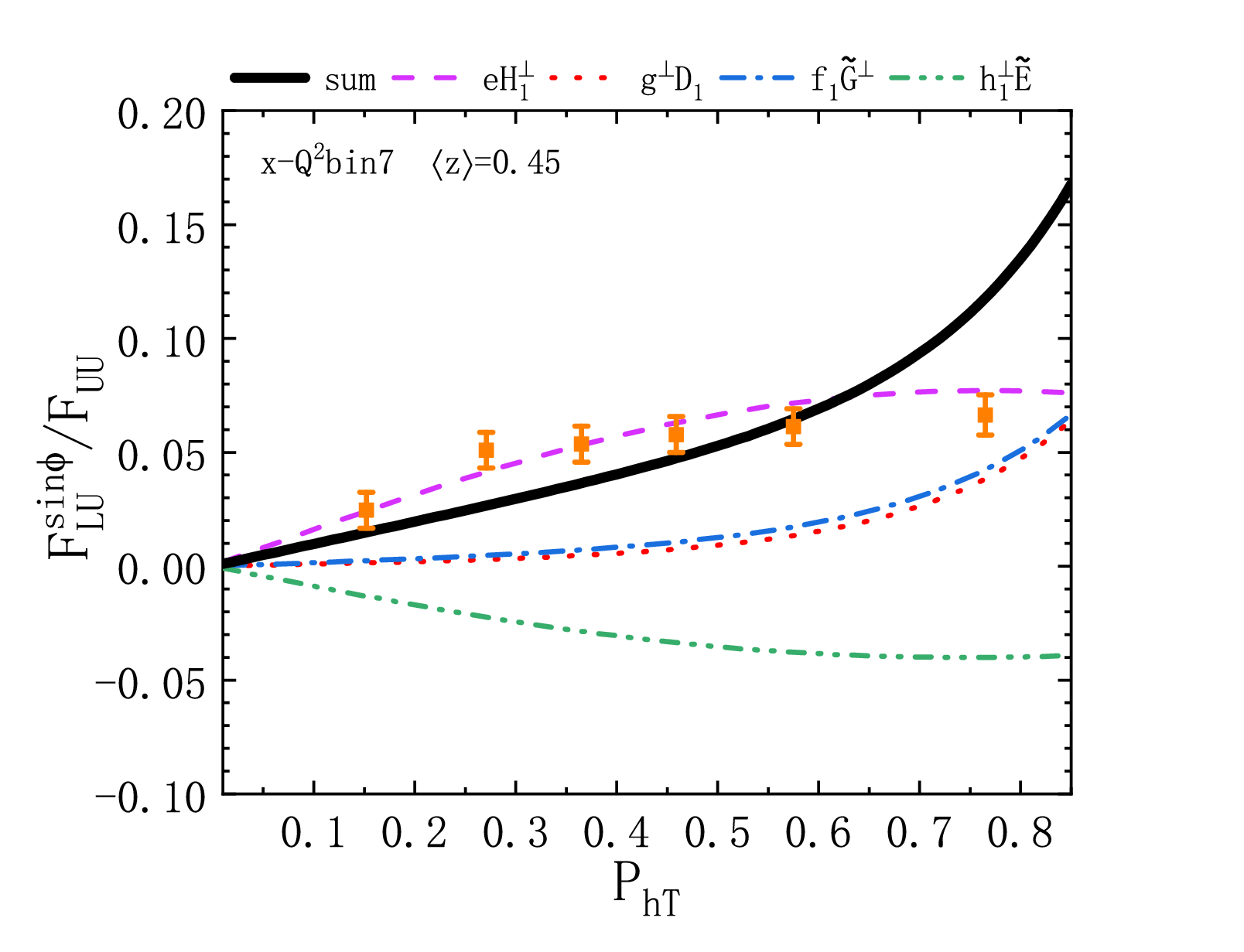}
  \includegraphics[width=0.325\columnwidth]{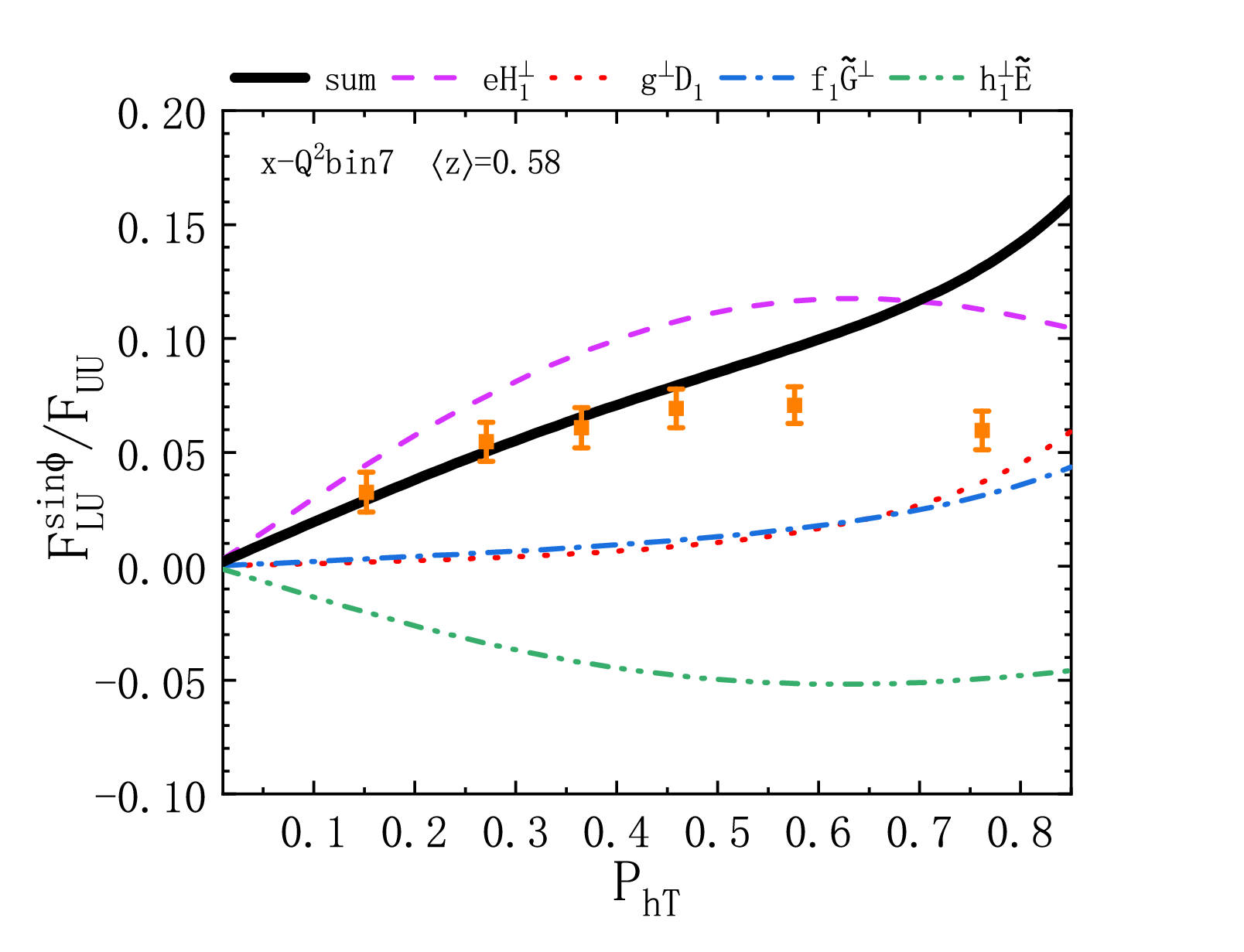}
  \includegraphics[width=0.325\columnwidth]{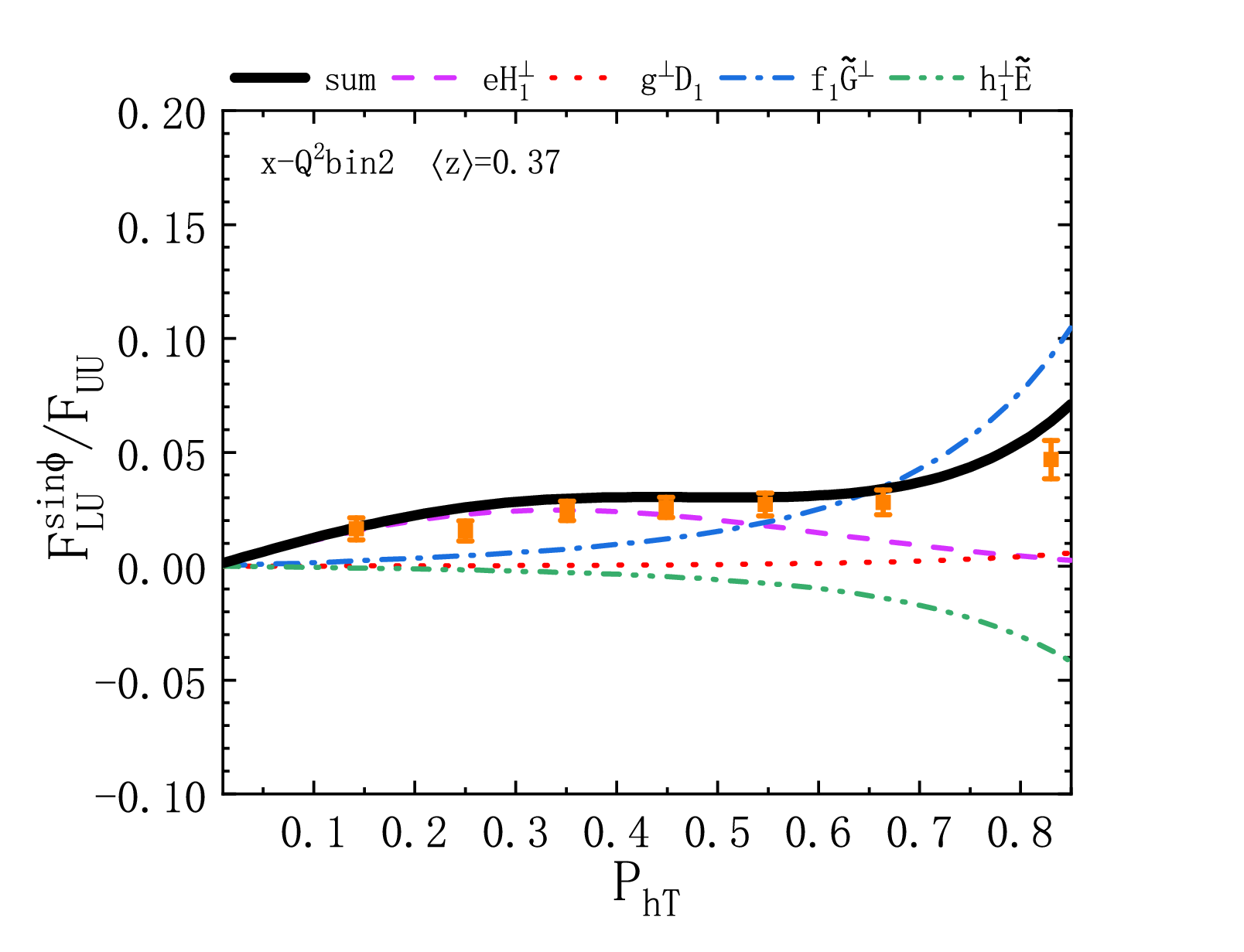}
  \includegraphics[width=0.325\columnwidth]{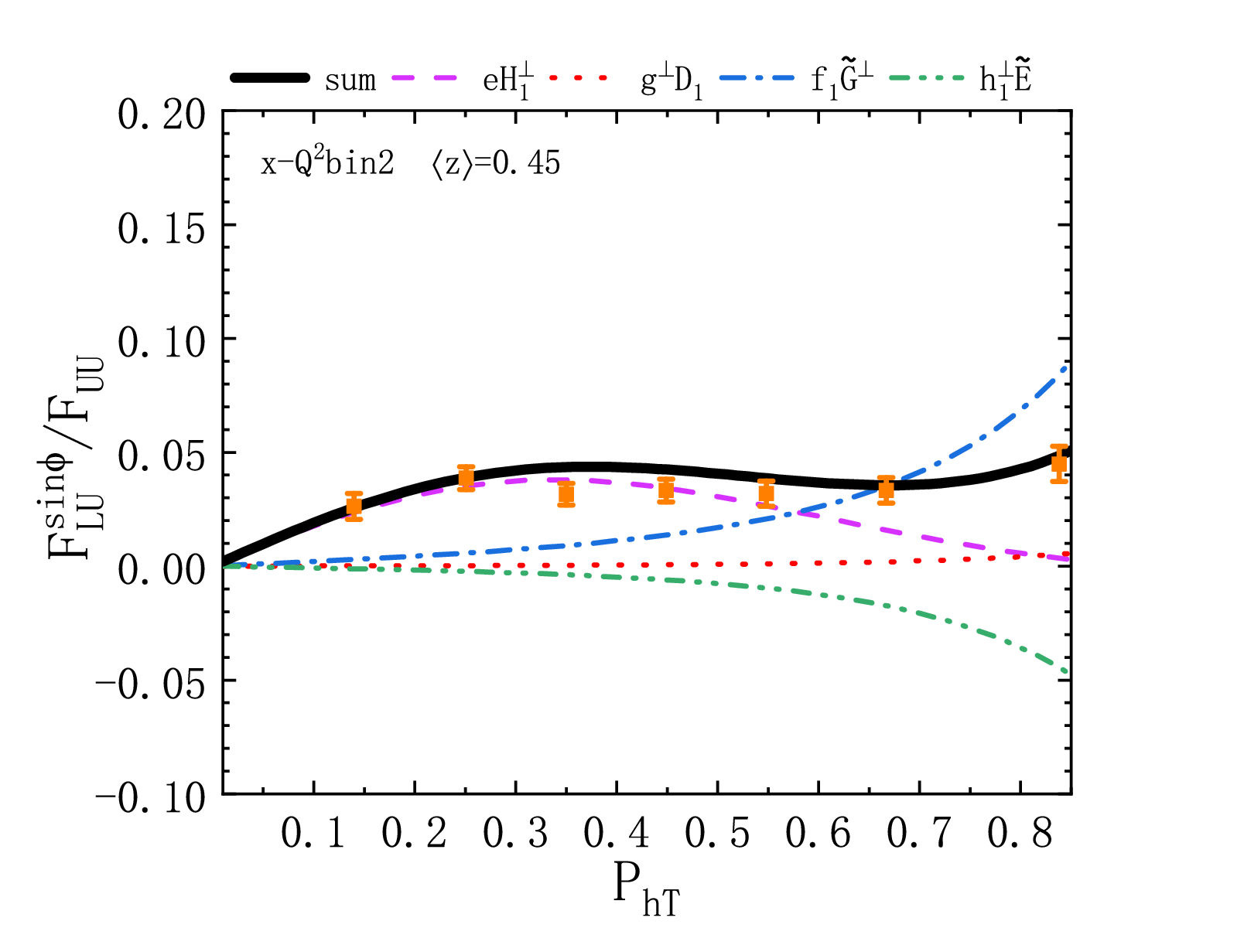}
  \includegraphics[width=0.325\columnwidth]{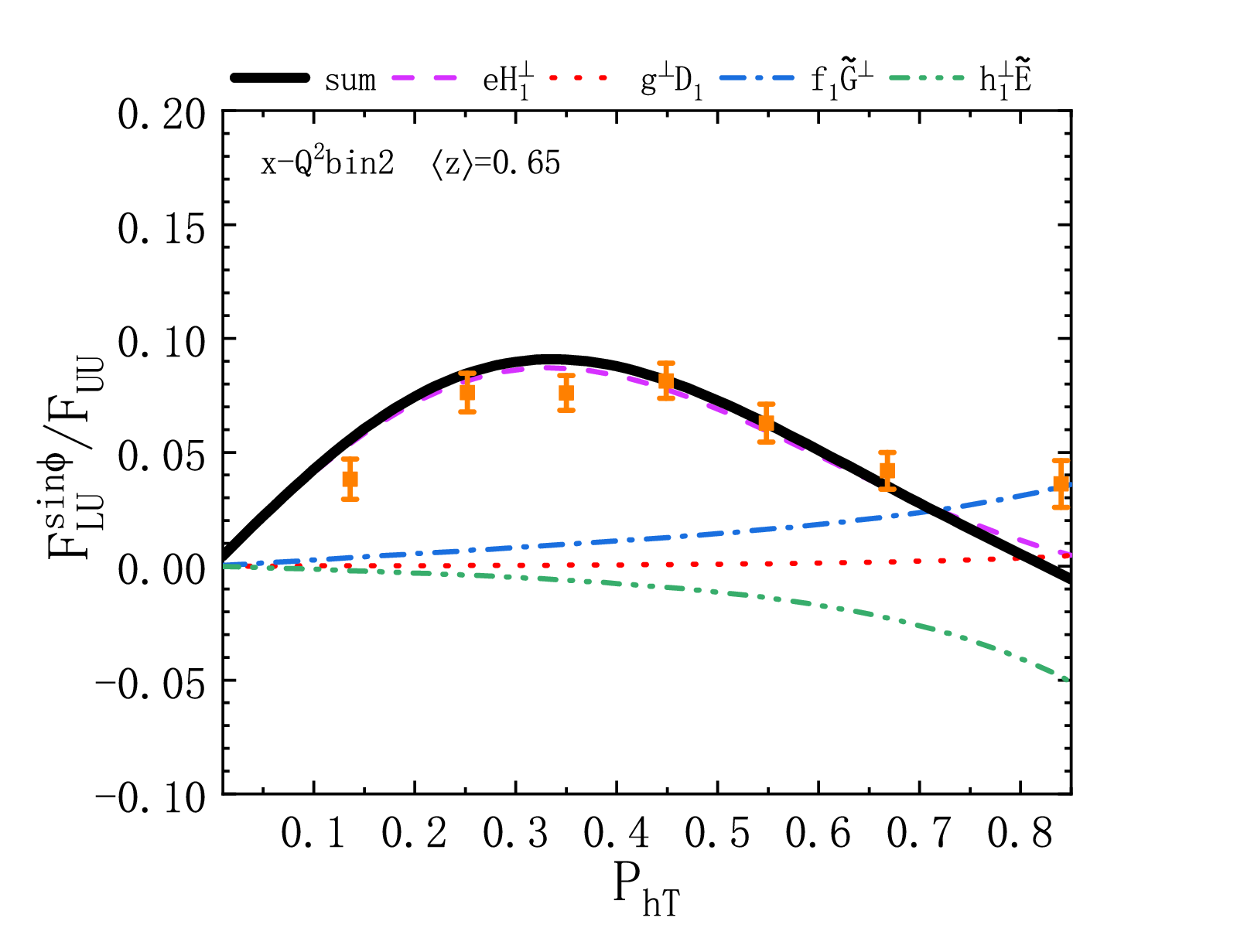}
  \includegraphics[width=0.325\columnwidth]{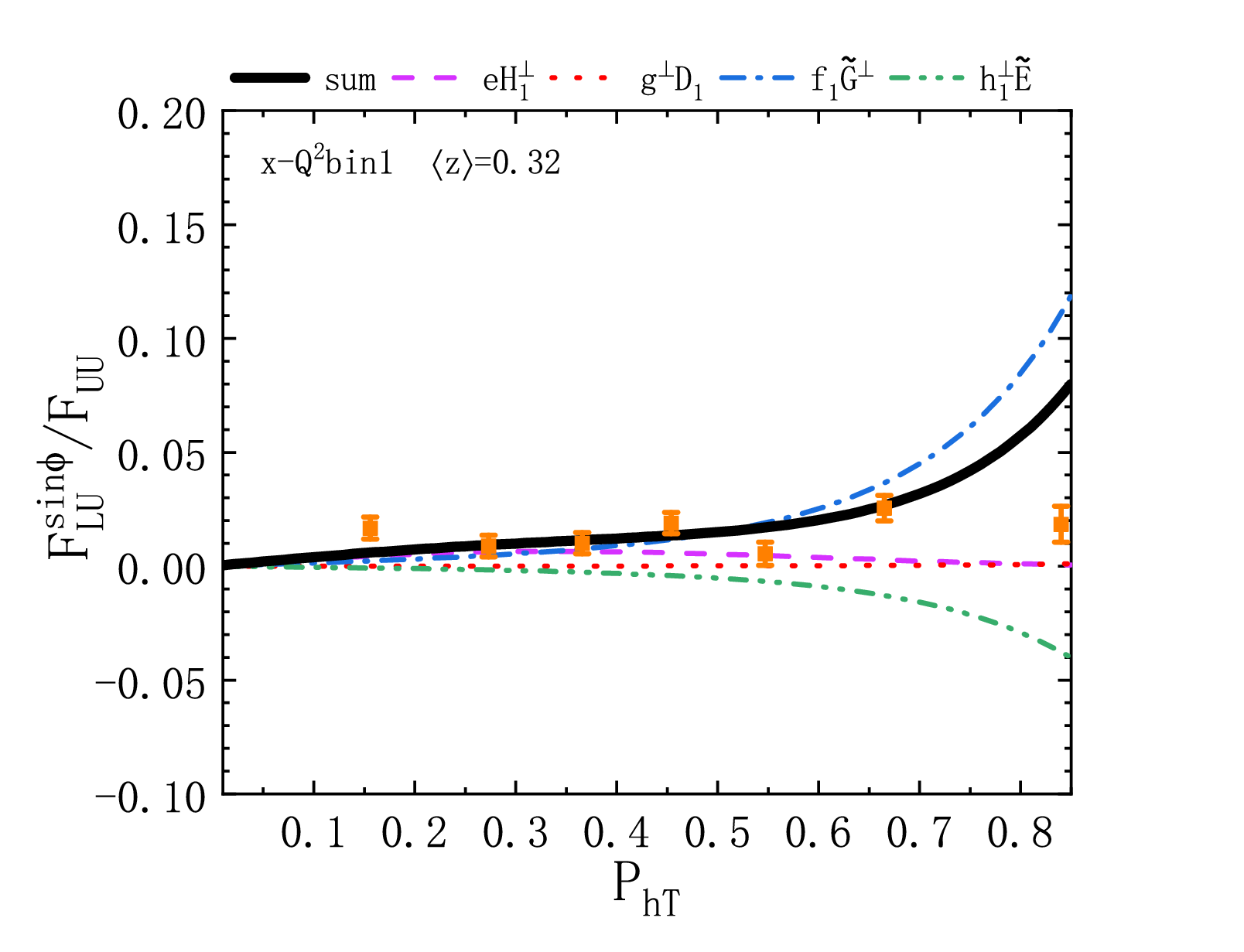}
  \includegraphics[width=0.325\columnwidth]{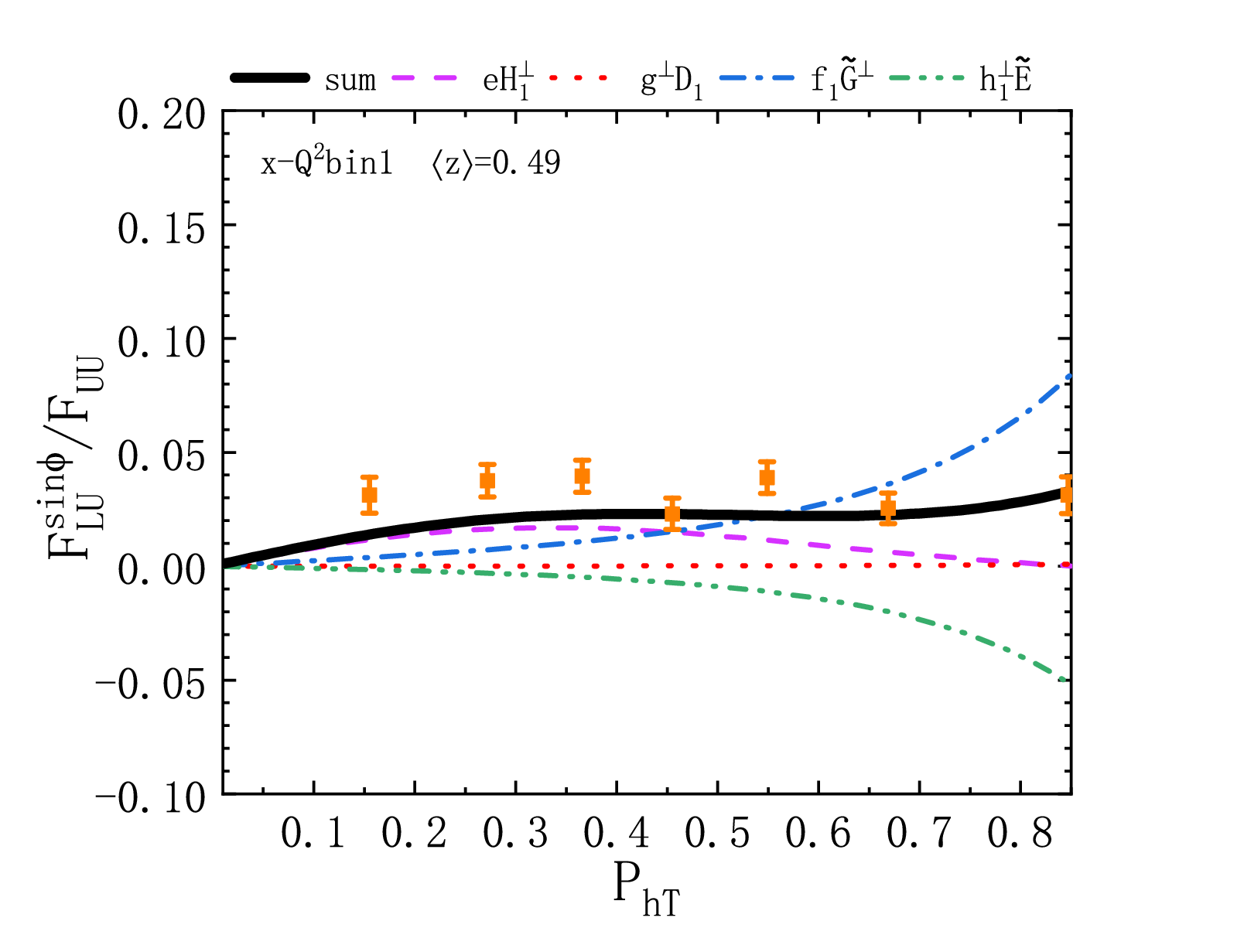}
  \includegraphics[width=0.325\columnwidth]{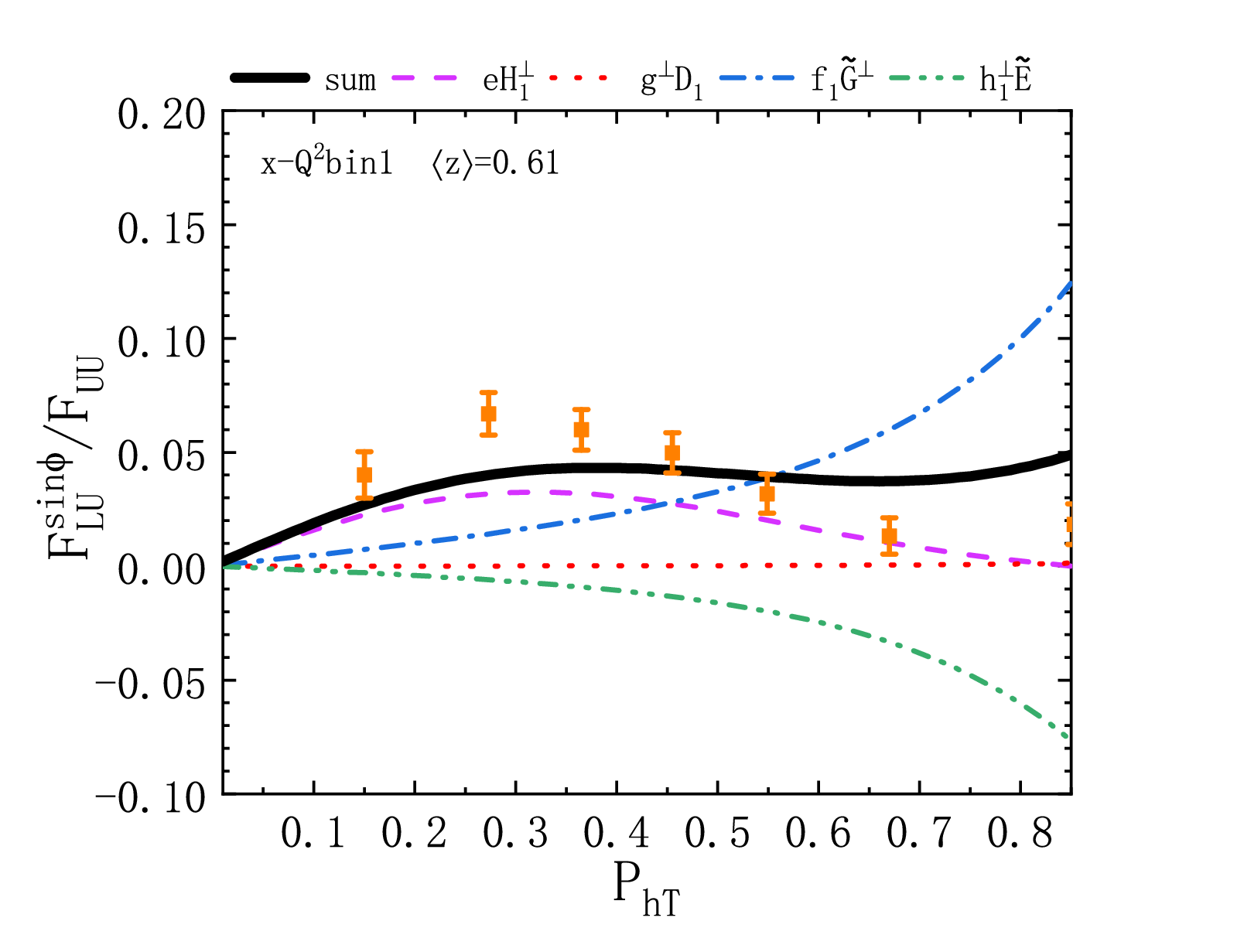}
   \caption{$P_{hT}$ dependence of $F^{\sin\phi}_{LU}/F_{UU}$ for increasing $z$ bins (left to right) and for different $Q^{2}$-$x_{B}$ bins (bin 1: $\left\langle Q^{2}\right\rangle$ = 1.71 GeV$^{2}$, $\left\langle x\right\rangle$ = 0.13, bin 2: $\left\langle Q^{2}\right\rangle$ = 2.02 GeV$^{2}$, $\left\langle x\right\rangle$ = 0.19, bin 7: $\left\langle Q^{2}\right\rangle$ = 4.89 GeV$^{2}$, $\left\langle x\right\rangle$ = 0.39, bin 9: $\left\langle Q^{2}\right\rangle$ = 6.55 GeV$^{2}$, $\left\langle x\right\rangle$ = 0.52). The contribution from $e  H^\perp_1$, $g^\perp D_1$, $f_1 \tilde{G}^{\perp }$, $h_1^{\perp } \tilde{E}$ and the sum are shown by the dashed, dotted, dash-dotted, dash-dot-dotted and solid lines, respectively. The full squares with error bars show the CLAS data~\cite{CLAS:2021opg} for comparison.}
  \label{fig:pht}
\end{figure}

In Fig.~\ref{fig:sum}, we present the numerical results of the ratio $F^{\sin\phi_h}_{LU}/F_{UU}$ for $\pi^+$ production at the kinematical region of CLAS. 
The $x, z $ and $P_{hT}$ dependent $F^{\sin\phi_h}_{LU}/F_{UU}$ with other variables integrated over the corresponding kinematical region are shown in the left, middle, and right panels, respectively.
Fig.~\ref{fig:z} (Fig.~\ref{fig:pht}) shows the $F^{\sin\phi_h}_{LU}/F_{UU}$ as functions of $z $ ($P_{hT}$) with selected $P_{hT}$ ($z$) in different bins of $x$ and $Q^2$.
In each figure, we
plot the contributions from $e  H^\perp_1$, $g^\perp D_1$, $f_1 \tilde{G}^{\perp }$, $h_1^{\perp } \tilde{E}$ and the sum of the four terms using dashed, dotted, dash-dotted, dash-dot-dotted and solid
lines, respectively.
As a comparison, we
also show the experimental data with error bars measured by CLAS Collaboration~\cite{CLAS:2021opg}.

As can be seen from the figures, we provide a good reproduction of the trend of the CLAS data. 
Our numerical results indicate that the $e H^\perp_1$ term plays a critical role in the calculation of $F^{\sin\phi_h}_{LU}/F_{UU}$ and governs the trend of the curves over the kinematic range.
In the small $x$ region, our theoretical calculations fail to reproduce the data well, as can be seen in Fig.~\ref{fig:sum}. $x$ dependent physical observables are sensitive to the PDFs; thus, further constraints on $e(x)$ will help us better understand their physical implications.
In particular, the contribution arising from the $h_1^{\perp } \tilde{E}$ term is sizable and uniformly negative, greatly affecting the $F^{\sin\phi_h}_{LU}/F_{UU}$.
The contribution of the $f_1 \tilde{G}^{\perp }$ term becomes increasingly important in large $P_{hT}$ kinematic regions.
Our results indicate that 
twist-3 FFs $ \tilde{G}^{\perp }$ and $\tilde{E}$ play significant roles
in the BSA $A^{\sin\phi_h}_{LU}$ and cannot
be neglected.
This finding provides a nontrivial indication of the limitations of the WW approximation.
Further experimental constraints and more precise extractions of twist-3 PDFs and FFs will be an important ingredient toward
the full understanding of the nucleon spin structure and the hadronization mechanism.
Notably, the DGLAP evolution in $Q^2$ of the model twist-3 PDFs and FFs is neglected in our calculation, and including it will be an improvement for future studies.

\section{CONCLUSION}
\label{conclusion}
In this work, we investigated the beam single-spin asymmetry $A_{LU}^{\sin\phi_h}$ for $\pi^+$ production in the SIDIS process with a longitudinally polarized electron beam scattered off the unpolarized proton target.
Four twist‑3 contributions, namely the $eH_1^\perp$, $g^\perp D_1$, $f_1\tilde{G}^\perp$, and $h_1^\perp\tilde{E}$ terms, were simultaneously included in our numerical calculations. 
The twist-3 parton distribution functions $e$ and $g^\perp$, as well as the twist-3 fragmentation functions $\tilde{G}^\perp$ and $E$, were evaluated using the spectator model, while twist-2 inputs were taken from available parameterizations.
We compared our theoretical results with the CLAS measurement data in the corresponding kinematic region. Our calculation can reasonably reproduce the overall trend of the measurement. 
It can be found that the $e H_1^\perp$ term dominates the behavior of $A_{LU}^{\sin\phi_h}$, suggesting that the twist-3 PDF $e(x)$ may play a critical role in describing the observables. 
Meanwhile, the $h_1^\perp\tilde{E}$ and $f_1\tilde{G}^\perp$ terms yield  sizable contributions and considerably modify the asymmetry, which indicates that twist-3 FFs are non-negligible and carry significant importance in understanding BSA $A_{LU}^{\sin \phi_h}$. 
This result will provide a cross check on the validity of the WW approximation on the twist-3 FFs.
Future, more comprehensive, multidimensional, and high precision data are expected to further constrain the twist-3 PDFs and FFs, which will deepen our understanding of the non-perturbative physics encoded in twist-3 correlation functions and advance our knowledge of the nucleon three-dimensional spin structure and the hadronization mechanism.
In addition, the DGLAP evolution of the twist-3 functions is not included in our calculation, which will be a promising improvement in the future.

\section*{Acknowledgements}
This work was supported by the National Natural Science Foundation of China (Grant No. 12305088).

\end{document}